\pdfoutput=1
\documentclass[fleqn,10pt]{wlscirep}
\usepackage[utf8]{inputenc}
\usepackage[T1]{fontenc}
\usepackage{graphicx}
\usepackage{listings}
\usepackage{mathtools}
\usepackage{siunitx}
\usepackage{xcolor}
\AtBeginDocument{\RenewCommandCopy\qty\SI}
\usepackage{physics}
\DeclareSymbolFont{boldoperators}{OT1}{cmr}{bx}{n}
\SetSymbolFont{boldoperators}{bold}{OT1}{cmr}{bx}{n}
\edef\bar{\unexpanded{\protect\mathaccentV{bar}}\number\symboldoperators16}

\DeclareUnicodeCharacter{2212}{-}

\usepackage[font=small,labelfont=bf, figurename=Fig.]{caption}

\usepackage{adjustbox}

\title{Comparing Bragg coherent diffraction imaging and molecular statics simulations to investigate three-dimensional strain field in metallic nanocrystals}

\author[1,2,3,*]{Maxime Dupraz}
\author[4]{Guillaume Beutier}
\author[4]{Marc Verdier}
\author[2]{Steven J. Leake}
\author[1,2,5]{Ewen Bellec}
\author[1,2]{Corentin Chatelier}
\author[6,7]{David Simonne}
\author[1,2]{Clément Atlan}
\author[8]{Eugen Rabkin}
\author[2]{Tobias Schulli}
\author[9]{Stéphane Labat}
\author[1,2,*]{Marie-Ingrid Richard}
\affil[1]{Univ. Grenoble Alpes, CEA Grenoble, IRIG, MEM, NRX, 17 rue des Martyrs 38000 Grenoble, France}
\affil[2]{ESRF - The European Synchrotron, 71 Avenue des Martyrs, Grenoble 38000, France} 
\affil[3]{ANAXAM, Park Innovaare, Parkstrasse 1, CH-5234 Villigen, Switzerland} 
\affil[4]{Univ. Grenoble Alpes, CNRS, Grenoble INP, SIMaP, F-38000 Grenoble, France}
\affil[5]{Institut Néel (UPR CNRS 2940), Université Grenoble Alpes, 25 Avenue des Martyrs, Grenoble 38042, France}
\affil[6]{Synchrotron SOLEIL, L’Orme des Merisiers, Saint-Aubin, 91192 Gif-sur-Yvette, France}
\affil[7]{Department of Nuclear Science and Engineering, Massachusetts Institute of Technology, 77 Massachusetts Ave., Cambridge, 02139, MA, United States}
\affil[8]{Department of Materials Science and Engineering, Technion-Israel Institute of Technology, 3200003, Haifa, Israel}
\affil[9]{Aix Marseille Universit\'{e}, CNRS, Universit\'{e} de Toulon, IM2NP UMR 7334, 13397 Marseille, France}
\affil[*]{maxime.dupraz@anaxam.ch, mrichard@esrf.fr}

\begin{abstract}
{Understanding three-dimensional (3D) strain and displacement fields in metallic nanocrystals is essential for linking structure to function at the nanoscale. Here, we compare Bragg coherent X-ray diffraction imaging with atomistic modeling to resolve and interpret 3D strain distributions in individual nanocrystals. Bragg coherent X-ray diffraction imaging reveals detailed defect structures and heterogeneous surface relaxation. These features are quantitatively reproduced through simulations of nanocrystals, typically a few tens of nanometres in size, using interatomic potentials, from which diffraction patterns, as well as three-dimensional displacement and strain fields, are computed, enabling direct comparison with experiment. We assess how material choice, interatomic potential, particle size, voxel resolution and boundary conditions shape the resulting strain maps. For supported metal nanocrystals, we show that the 3D strain distribution is governed by the relaxation of free surfaces toward the equilibrium crystal shape, together with interfacial strain arising from thermal mismatch during sample preparation. We further highlight the potential of emerging machine-learning interatomic potentials to bridge the gap between current atomistic models and realistic large-scale simulations.}

\end{abstract}
\begin{document}

\flushbottom
\maketitle
\thispagestyle{empty}

\section*{Introduction}

Current technological efforts in material processing have focused on nanomaterials such as nanocrystal (NC) catalysts\cite{altammar_review_2023}. The case of metallic NCs is of particular interest because of their diverse applications\cite{yaqoob_recent_2020,vijayaram_applications_2024,shahalaei_review_2024}. 
The performance of these materials is affected by their shape and by the exact configuration of their surface. Surface reconstruction or surface induced strain may also affect their behavior. Of particular interest is the structure of equilibrium crystal shape (ECS). The surface structure of an equilibrium shape is driven by the orientation dependence of the surface free energy of a crystal\cite{Winterbottom1967}. Surface atoms have fewer interatomic bonds than their bulk counterparts and they often relax and reconstruct on extended two-dimensional surfaces. Generally the study of the displacement of the topmost atomic layers is sufficient to describe the surface strain. The situation is complicated in the case of nanocrystals, where the relaxation of the free-surfaces exhibit some coordination dependence\cite{Huang2008}. Understanding the relaxation of surface atoms is of great importance due to the large impact they have on surface energies and interfacial stability\cite{Ibach1997} and as a consequence on the resulting ECS. More importantly, the relaxation of free-surfaces has a large impact on the mechanical\cite{francis_mechanical_2015}, electronic\cite{desjonqueres_surface_1979} or catalytic\cite{wang_direct_2016} properties of nanocrystals. Lattice strain\cite{wang_direct_2016} has indeed a considerable influence on the reactivity of metal surfaces. By modifying the distances between surface atoms, tensile or compressive lattice strain induces an upward or downward shift of the \textit{d}-band center\cite{mavrikakis_1998}, resulting, respectively, in a strengthening or weakening of the bonding to adsorbed reacting species. Therefore, a better understanding of the relaxation mechanisms and of the surface strain state is required to design nanomaterials with enhanced properties. 
Transmission electron microscopy provides two-dimensional (2D) projected images of NCs with a resolution and sensitivity to the atomic level\cite{Wang2013,Sun2015}. However, the technique is restricted by the low-penetration depth of electrons to thin samples, or samples which can be cut or milled to a thickness of few tens of nanometers. In addition, the 3D information is challenging to extract. Alternatively, scanning electron microscopy (SEM) can be used to study the equilibrium shape of the crystal because it produces a single view of the sample surface. However, the technique is limited in resolution and cannot be used to image the strain state or probe the degree of crystallinity. Bragg Coherent Diffraction Imaging (BCDI) takes advantage of the larger penetration depth of X-rays and can be used to acquire 3D strain maps in sub-micron objects with a resolution of the order of 10 nm without requiring complex sample preparation\cite{robinson_coherent_2009}. Due to its high strain sensitivity, the technique has been used successfully to reveal bulk and surface strain dynamics \textit{in situ}, as well as to localise active sites during the catalytic reaction\cite{ulvestad_situ_2016,kim_active_2018,passos_three-dimensional_2020} and to probe structural evolution during mechanical loading \cite{Dupraz2017}.

Parallel to the advent of BCDI, large scale atomistic simulations have now established themselves as a valuable tool in advancing  our understanding of both the mechanical properties and deformation mechanisms of NCs\cite{jianjun_atomistic_2013,li_atomistic_2015,reischl_atomistic_2017,amodeo_modeling_2021,erbi_tuning_2023}. Facilitated by rapid increases in computational power, they can now be used to study systems with several hundreds of millions of atoms corresponding to a few hundred nanometers in size. Because the size, shape, deformation, or boundary conditions of the modeled NCs can be controlled in extensive detail, atomistic simulations like molecular statics (MS) can be used to model different sources of strain in NCs such as (i) the mismatch strain at the substrate / particle interface, (ii) the thermoelastic strain induced by thermal treatment, and (iii) the surface strain produced by the relaxation of free surfaces. By varying each source of strain, one can also understand their relative contribution.

In the present study, we compare experimental measurements and numerical simulations to investigate the 3D strain distribution in metallic NCs. In the first section, we describe the simulation pipeline used in this work. Next, we present the key parameters needed to accurately model the 3D strain distribution in NCs to gain a good agreement between experiment and simulation. We discuss in particular among others the influence of size effects, choice of material/potential, boundary conditions and illustrate the importance of these parameters by comparing the calculated 3D strain and displacement fields with the experimental ones in several systems. We then discuss how simulated data can aid in the interpretation of experimental results. As one example, combining BCDI with simulation makes it possible to estimate the full vectorial displacement field and strain tensor from a single Bragg reflection measurement. Finally, we discuss the advent of machine learning interatomic potentials which have emerged as a compromise in terms of accuracy and computational efficiency.

\subsubsection*{Modelling nanocrystals}
\label{modeling}

\begin{figure}[htb!]
\centering
\includegraphics[width=0.9\textwidth, angle=0]{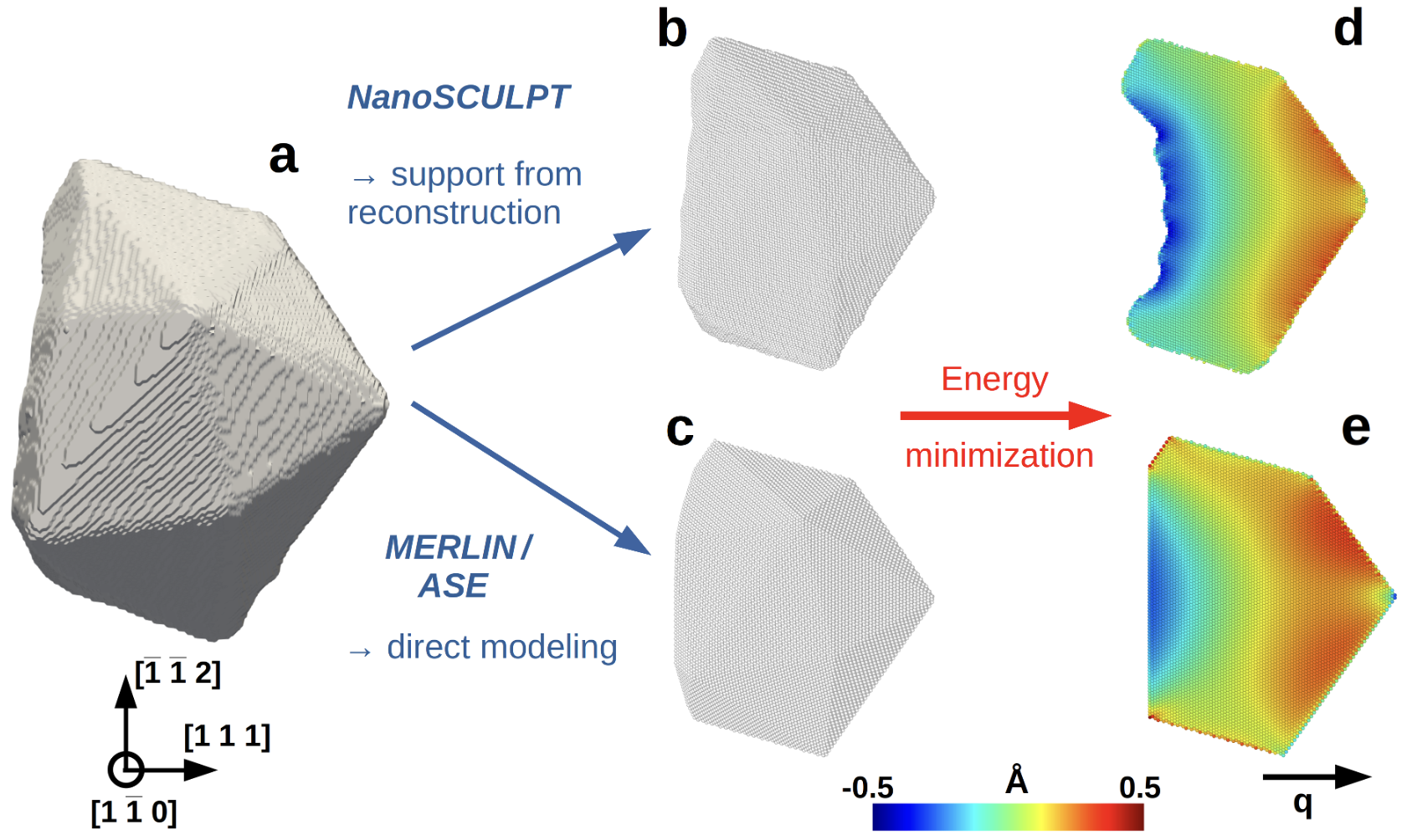}
\caption{\textit{Schematics of the framework to model the NCs}. \textbf{a} Support extracted from the reconstructed NCs exhibiting well defined facets. \textbf{b} The shape of the NC is extracted from the experimental support and filled with atoms using NanoSCULPT\cite{Prakash2016}. \textbf{c} Alternatively, the corresponding simulated NC is constructed using MERLIN\cite{Rodney2010} by cutting atomic planes along specific crystallographic directions from a cube of atoms or by using the atomic simulation environment (ASE), a Python library for working with atoms\cite{larsen_atomic_2017}. \textbf{d-e} The simulated NCs are then relaxed using LAMMPS\cite{Lammps1995} to obtain the equilibrium displacement field. The black arrow shows the direction of the scattering vector, \textbf{q}, \textit{i.e.} the direction of one component of the atomic displacement field \textit{u$_{111}$} represented in the figure after energy minimization (here $q // [111]$).}
\label{fig:modeling}
\end{figure}

Three types of nanocrystals were simulated: (1) free-standing Pt tetrahexahedral (THH) nanocrystals~\cite{tian_synthesis_2007}, (2) dewetted twinned Au NCs, and (3) dewetted, highly faceted Pt NCs. To model the experimental NCs accurately (see the \textit{Sample growth} and \textit{Bragg coherent diffraction imaging} sections in Methods), several material simulation tools were used.

The first approach relies on the atomistic simulation code MERLIN~\cite{Rodney2010}; the Atomic Simulation Environment (ASE)~\cite{larsen_atomic_2017}, a Python package for setting up, steering, and analyzing atomistic simulations, could also be used. A cube of atoms is generated and cut along specific crystallographic directions based on the geometry of the nanocrystal. The Pt THH particle is composed of 24 facets of the $\{2\,1\,0\}$ type and a $(1\,1\,1)$ interface plane; as shown in Figure~\ref{fig:modeling}(c), cutting the planes along these crystallographic directions yields an NC shape consistent with the experimental one (Figure~\ref{fig:modeling}(a)). The geometry of the other two NCs is derived from the Wulff construction~\cite{wulffzur1901}, \textit{i.e.}, the equilibrium shape of a free-standing crystallite obtained from the Gibbs thermodynamic principle~\cite{gibbs_method_1873}, which minimizes the total surface free energy associated with the crystal--medium interface. To account for the solid--solid interface present in the experimental nanocrystals (\textit{i.e.}, the underlying substrate), the so-called Winterbottom shape, a truncated Wulff construction, is used instead~\cite{Winterbottom1967}. The dewetted twinned Au NC exposes only $\{1\,1\,1\}$- and $\{1\,0\,0\}$-type facets and can be modeled by cutting the surface planes according to the ratio of surface energies $\gamma_{111}/\gamma_{100}$ and $\gamma_{110}/\gamma_{100}$. The solid-state dewetted Pt NCs, on the other hand, exhibit four facet families ($\{1\,1\,1\}$, $\{1\,0\,0\}$, $\{1\,1\,0\}$, and $\{1\,1\,3\}$) with the cut planes positioned according to the ratios $\gamma_{111}/\gamma_{100}$, $\gamma_{110}/\gamma_{100}$, and $\gamma_{113}/\gamma_{100}$. Note that the ratios used for the twinned Au and Pt NCs differ from the theoretical surface energies of Pt~\cite{Tran2016, Tran2019, Zheng2019}, implying that the nanocrystals did not reach their thermodynamic equilibrium shape.

While this approach is well suited to NCs with well-defined facets, such as those presented here, it is less suitable for more complex, irregular sample shapes: for instance, the hole at the substrate/NP interface cannot be modeled accurately with MERLIN (Figure~\ref{fig:modeling}(d)), and the rough, curved regions between facets are approximated as sharp edges. Although these curved regions are limited in extent compared with the flat facets, their contribution to the surface strain has been clearly demonstrated~\cite{watari_differential_2011} and should introduce some discrepancies in the simulated strain distribution.

To address these issues, an alternative approach is to model the NC directly from its 3D shape as reconstructed from the experimental measurement. This can be achieved with the software NanoSCULPT~\cite{Prakash2016} (see Figures~\ref{fig:modeling}(b)--(e)), which fills a volume extracted from the experimental data with atoms according to the crystallographic information also derived from the experiment. With this approach, the simulated shape closely matches the experimental one; however, extracting the shape from the reconstructed support can introduce artificial roughness on otherwise flat facets, resulting in atomic steps that are not necessarily observed in the experimental NCs.

Several crystal sizes were considered in this study, ranging from $40\times40\times40$ to $500\times500\times500$ unit cells, corresponding to $15\,\mathrm{nm}$ ($1.5\times10^{5}$ atoms) for the smallest configurations and $200\,\mathrm{nm}$ ($2.3\times10^{8}$ atoms) for the largest.

\subsubsection*{Energy minimization}

\paragraph{} Once the atomistic configurations are generated, the next step is to obtain accurate and realistic relaxed configurations that reproduce as faithfully as possible the displacement fields measured in the experimental particle. To do so, interactions between atoms were modeled with different embedded-atom model (EAM) potentials. For Al, Ag, Au and Cu, we used the EAM potentials developed by Mishin \textit{\textit{et al.}} \cite{Mishin1999}, Williams \textit{\textit{et al.}} \cite{Williams2006} and Grochola \textit{\textit{et al.}} \cite{Grochola2005}. For Pt, we considered three EAM potentials that predict different elastic properties and surface energies (Foiles \textit{\textit{et al.}}\cite{Foiles1986}, Zhou \textit{\textit{et al.}}\cite{Zhou2004} and Sheng \textit{\textit{et al.}}\cite{Sheng2011}) to evaluate the influence of the potential on the calculated 3D strain field.

Molecular statics simulations were made with the open-source Large-scale Atomic/Molecular Massively Parallel Simulator (LAMMPS)\cite{Lammps1995}. The NCs were relaxed at 0 Kelvin using a conjugate gradient algorithm to obtain the equilibrium displacement and strain fields. In this work, we used the Polak-Ribière version of this algorithm: at each iteration, the force gradient is combined with the previous iteration to compute a new search direction perpendicular (or conjugate) to the previous search direction.

\subsubsection*{Calculation of the three dimensional coherent x-ray diffraction patterns (CXDPs)}

\begin{figure}[htb!]
\centering
\includegraphics[width=0.99\textwidth, angle=0]{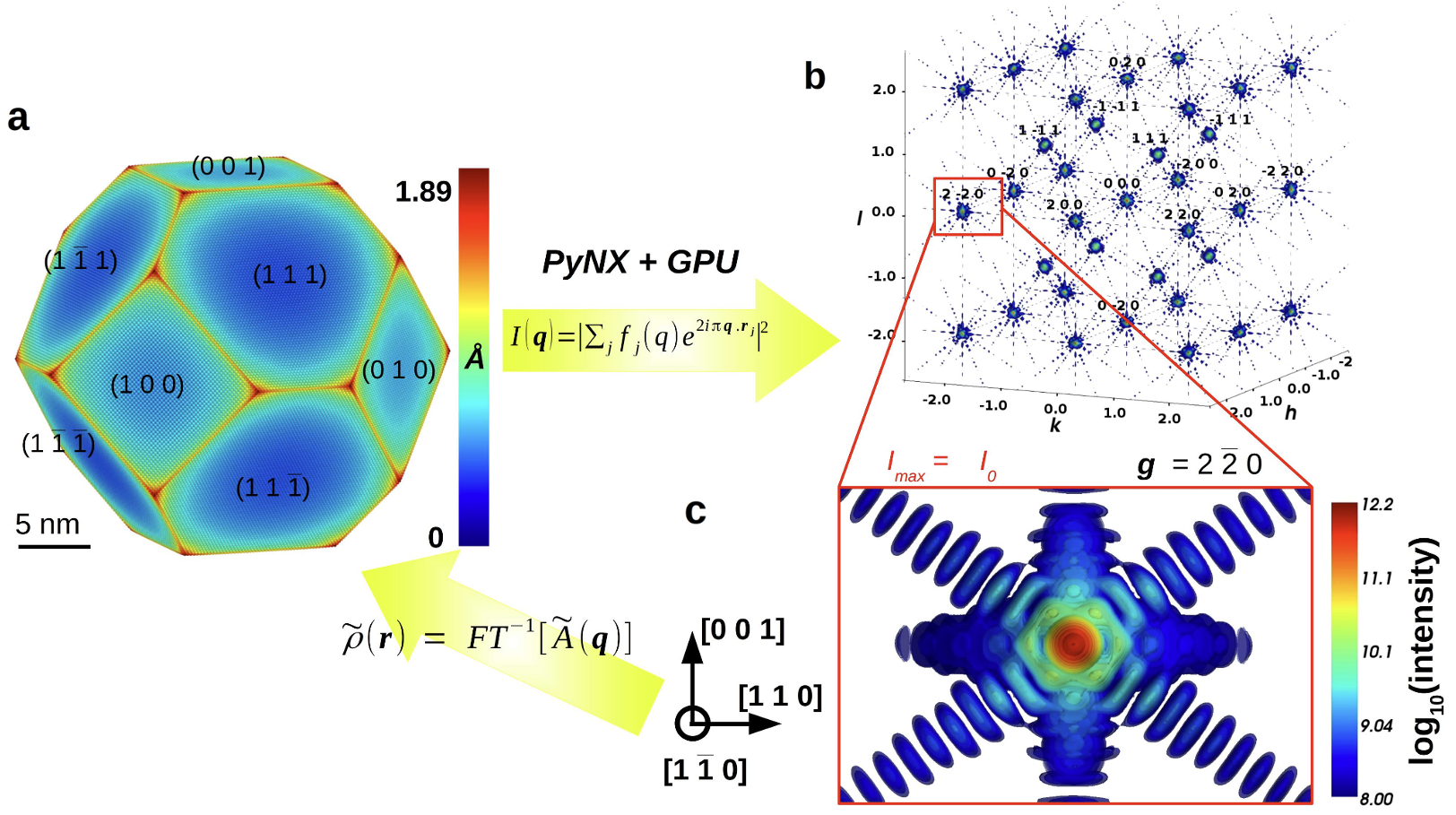}
\caption{\textit{Calculation of the 3D scattering intensity and of the complex nanocrystal density.} \textbf{a} Defect-free Au nanocrystal of Wulff geometry and size of 30 × 30 × 30 nm$^3$. The colour scale encodes the magnitude of displacements of the surface atoms after relaxation. \textbf{b} Three-dimensional intensity map of the corresponding reciprocal space. \textbf{c} Zoom on the Bragg reflection \textbf{g} = $[2 \overline{2} 0]$. The area of the reciprocal space is equal to 0.045 \r{A}$^{−1}$ × 0.0675 \r{A}$^{−1}$. From the reciprocal space amplitude A(\textbf{q}), one can use Eq. \ref{eq:eq2} to retrieve the complex nanocrystal density $\tilde{\rho}(\textbf{r})$.}
\label{fig:pipeline}
\end{figure}

\paragraph{} The last step in dataset creation is the calculation of the three-dimensional CXDPs from the atomistic configurations. This is done by summing the amplitudes scattered by each atom with its phase factor, following a kinematic approximation (see Figure \ref{fig:pipeline}): 
\begin{equation}
\ I(\textbf{q})= \lvert \tilde{A}(\textbf{q}) \rvert^2= \lvert \sum_{j} f_j(\textbf{q}) e^{-2\pi i \textbf{q.r}_j } \rvert^2,
\label{eq:eq1} 
\end{equation}

where \textbf{q} is the scattering vector, $\tilde{A}(\textbf{q})$ the complex scattered amplitude,  $f_{j}$(\textbf{q}) and $r_{j}$ are respectively the atomic scattering factor and the position of atom \textit{j}. Note that the alternative crystallographic convention is used in this manuscript, \textit{i.e.} the 2$\pi$ factor is not included in $q$, which implies that a given \textit{q} value corresponds to a real space distance $d$ of $q = 1/d$. The computation is performed with a GPU using the PyNX\cite{Favre-Nicolin2011pynx} scattering package, which considerably speeds up the calculation of the CXDPs. Given the large number of atoms ($10^5$ – $10^6$ atoms) and the large number of CXDPs that are generated for each dataset (2,000 - 15,000), the calculations are performed on $64\times64\times64$ reciprocal space points. The size of the 3D array is a trade-off between achieving a high-enough resolution in the reciprocal space, which is required for an accurate comparison with the experimental CXDPs and keeping the time required to generate the dataset reasonable. Using a Power9 machine, each CXDP is calculated in $\sim$0.25 second for the small configurations and $\sim$2 seconds for the large configurations. A dataset containing 10,000 CXDPs is therefore typically generated in 40 minutes for the small nanocrystals and 6 hours for the large ones. 

\subsubsection*{Calculation and visualization of the 3D displacement and strain fields}

The real-space displacement field, $\mathbf{u}(\mathbf{r})$, is determined using two independent approaches. The first approach is based on the inverse Fourier transform (\textit{iFT}) of the complex scattered amplitude, whereas the second approach directly uses the relaxed atomic positions obtained from the atomistic simulation and analyzes them using OVITO~\cite{Stukowski2009}.

The first method relies on the calculation of the atomic scattering quantity $\tilde{\rho}(\textbf{r})$ directly from the complex scattered amplitude $\tilde{A}(\textbf{q})$. $\tilde{\rho}(\textbf{r})$ is the complex sample density/object, whose amplitude is the real Bragg electronic density $\rho(\textbf{r})$ and whose phase, $\phi(\textbf{r})$, encodes the projection of the displacement field \textbf{u}(\textbf{r}) onto the scattering vector \textbf{g}. The complex sample density can be obtained by performing a simple inverse Fourier transform (\textit{iFT} or \textit{FT$^{-1}$}) of the scattered amplitude:
\begin{equation}
\ \tilde{\rho}(\textbf{r}) = \rho(\textbf{r})e^{2\pi i \textbf{g}.\textbf{u}(\textbf{r})} = \rho(\textbf{r})e^{i \phi(\textbf{r})} = FT^{-1}[\tilde{A}(\textbf{q})] = 
\int \tilde{A}(\mathbf{q})
e^{2\pi i\,\mathbf{q}\cdot\mathbf{r}}
\,d\mathbf{q}.
\label{eq:eq2} 
\end{equation}
The corresponding projected displacement field is therefore obtained from the phase of the complex sample density as:
\begin{equation}
    u_{\mathbf{g}}(\mathbf{r}) \equiv \mathbf{g}\cdot\mathbf{u}(\mathbf{r})
    = \frac{\phi(\mathbf{r})}{2\pi}.
    \label{eq:projected_displacement}
\end{equation}

The corresponding projected strain component, $\epsilon_{\mathbf{g}}(\mathbf{r})$, is then obtained by numerically differentiating the projected displacement along the direction of the scattering vector $\mathbf{g}$:
\begin{equation}
\epsilon_{\mathbf{g}}(\mathbf{r})
=
\frac{\partial u_{\mathbf{g}}(\mathbf{r})}{\partial l_{\mathbf{g}}}
=
\nabla u_{\mathbf{g}}(\mathbf{r})\cdot\hat{\mathbf{e}}{\mathbf{g}},
\label{eq}
\end{equation}
where $l_{\mathbf{g}}$ denotes the spatial coordinate along $\mathbf{g}$ and $\hat{\mathbf{e}}_{\mathbf{g}}=\mathbf{g}/|\mathbf{g}|$ is the corresponding unit vector. Hereafter, most of the simulations and measurements are performed around the \textbf{111} Bragg reflection. Accordingly, the displacement and strain fields presented in this work correspond to the components projected along the [111] direction, denoted by $u_{111}(\mathbf{r})$ and $\epsilon_{111}(\mathbf{r})$, respectively.

In this work, the strain refers to the \textit{heterogeneous strain}. It is calculated locally on a voxel-by-voxel basis with respect to a reference state for which the strain at the center of mass of the particle is set to zero. It therefore describes local spatial variations in the probed interplanar spacing relative to the reference state. Since the analysis is based on a single Bragg reflection, $\epsilon_{g}(\mathbf{r})$ describes the heterogeneity of the strain along the corresponding scattering-vector direction.

Most importantly, the displacement field is spatially sampled over the experimental voxel size, and the projected strain is subsequently obtained by differentiating this projected displacement along the scattering-vector direction. Consequently, when the displacement field is strongly heterogeneous within the spatial sampling interval, the resulting projected strain represents a spatially averaged projected strain along the scattering-vector direction rather than the local atomistic strain. Its apparent magnitude can therefore depend on the voxel size. The strain shown over the manuscript, $\epsilon_{\mathbf{g}}(\mathbf{r})$, is the “spatially averaged projected strain” or “voxel-averaged projected strain”.

Hereafter, the term \textit{strain} refers specifically to the voxel-averaged component of the heterogeneous strain field projected along the scattering-vector direction.

The second approach does not involve a Fourier transform. Instead, the displacement field is calculated directly from the relaxed atomic positions using OVITO~\cite{Stukowski2009}. The local atomic displacements are determined relative to the reference configuration (atomic configuration before relaxation), and the corresponding atomic strain tensor is calculated using the local deformation-gradient method implemented in OVITO~\cite{Dupraz2020}. The strain component along the scattering vector is then selected for comparison with the iFT approach. The resulting atomistic displacement and strain fields are then spatially averaged to enable a direct comparison with the fields obtained from the iFT approach.

\begin{figure}[htb!]
\centering
\includegraphics[width=0.85\textwidth, angle=0]{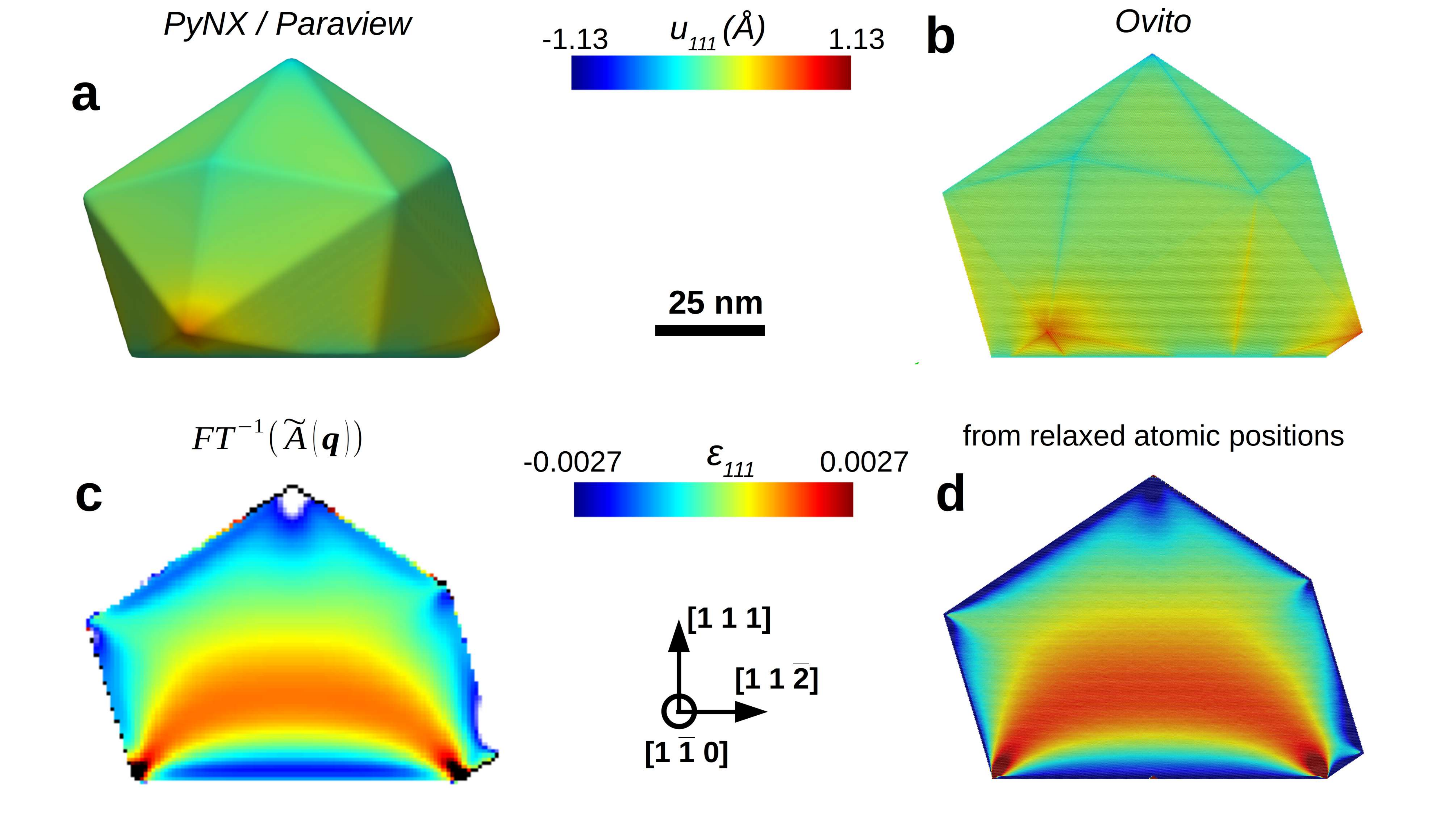}
\caption{\textit{Displacement and strain field calculated along the [111] direction}. \textbf{a} Displacement field retrieved from the inverse Fourier transform (iFT) of the scattered amplitude (RSV: 0.0783 \r{A}$^{-1}$ $\times$ 0.0787 \r{A}$^{-1}$ $\times$ 0.0781 \r{A}$^{-1}$, voxel size: 12.7609 \r{A}), visualization with Paraview. \textbf{b} Displacement field directly calculated from the relaxed atomic positions using Ovito. \textbf{c} Strain field retrieved from the iFT of the scattered amplitude (RSV: 0.0783 \r{A}$^{-1}$ $\times$ 0.0787 \r{A}$^{-1}$ $\times$ 0.0781 \r{A}$^{-1}$, voxel size: 12.7609 \r{A}), visualization with Paraview. \textbf{d} Strain field directly calculated from the relaxed atomic positions (Ovito) (cut-off radius: 10 \r{A}).}
\label{fig:ovito_paraview}
\end{figure}

The two approaches are compared in Fig. \ref{fig:ovito_paraview}. For a quantitative comparison, the atomistic displacement and strain fields are averaged over a characteristic length scale comparable to the real-space voxel size of the iFT reconstruction. They correspond to the displacement and heterogeneous strain fields, voxel-averaged and projected along the [111] direction, denoted by $u_{111}(\mathbf{r})$ and $\epsilon_{111}(\mathbf{r})$, respectively. In the present case, the voxel size is \SI{12.76}{\angstrom}, while an averaging radius of \SI{10}{\angstrom} is used in OVITO. Both approaches produce very similar displacement and strain fields, although slightly higher strain maxima are obtained from the OVITO analysis (see Fig. \ref{fig:ovito_paraview}b). This difference is consistent with the smaller spatial averaging length used in the atomistic analysis.

The two approaches have complementary advantages. The direct atomistic approach provides a local description of the displacement and strain at the atomic scale and does not require any Fourier transformation. However, its computational cost and memory requirements become significant for very large configurations. In particular, configurations containing more than $1.5\times10^7$ atoms are difficult to manipulate and visualize directly using OVITO because of the large amount of random-access memory (RAM) required. The iFT approach, in contrast, operates on the complex scattered amplitude and provides direct control over the real-space voxel size through the extent of the reciprocal-space volume considered. This makes it possible to choose a voxel size corresponding to the experimental spatial resolution and thereby facilitates a quantitative comparison between the simulated and experimental displacement fields. Supplementary Table~1 summarizes the computational time required to obtain the real-space displacement field from the simulated nanocrystals.

\section*{Results}

\subsection*{Size effect / voxel size}

If the different modeling methods presented in the previous section capture quite accurately the experimental shape of the NCs, the most obvious difference between the simulated and the experimental data is the significantly smaller size of the simulated NCs. 
We have seen in the previous section that the size of the modeled NCs ranges between 15 and 200 nm, corresponding to 150 $\times$ 10$^{3}$ and 230 $\times$ 10$^{6}$ atoms. This is significantly smaller than the size of the experimental NCs that we generally measure: 320 $\times$ 310 $\times$ 220 nm$^3$, 635 $\times$ 665 $\times$ 445 nm$^3$ for the dewetted Pt NCs (hereafter referred to as NC300 and NC650, respectively); 460 $\times$ 410 $\times$ 340 nm$^3$ for the THH NC and finally 360 $\times$ 324 $\times$ 138 nm$^3$ for the Au twinned NC. This corresponds to 7200 $\times$ 10$^{6}$ and 840 $\times$ 10$^{6}$ atoms for NC650 and NC300 respectively; 1800 $\times$ 10$^{6}$ atoms for the THH NC and 580 $\times$ 10$^{6}$ for the Au twinned NC. Above 500 $\times$ 10$^{6}$ atoms, MERLIN becomes impractical due to memory limitations. This raises important questions on the impact of the size of the NC on the strain distribution. Can we capture the experimental strain distribution qualitatively and even quantitatively using smaller simulated NCs? 

\begin{figure}[htb!]
\centering
\includegraphics[width=0.98\textwidth, angle=0]{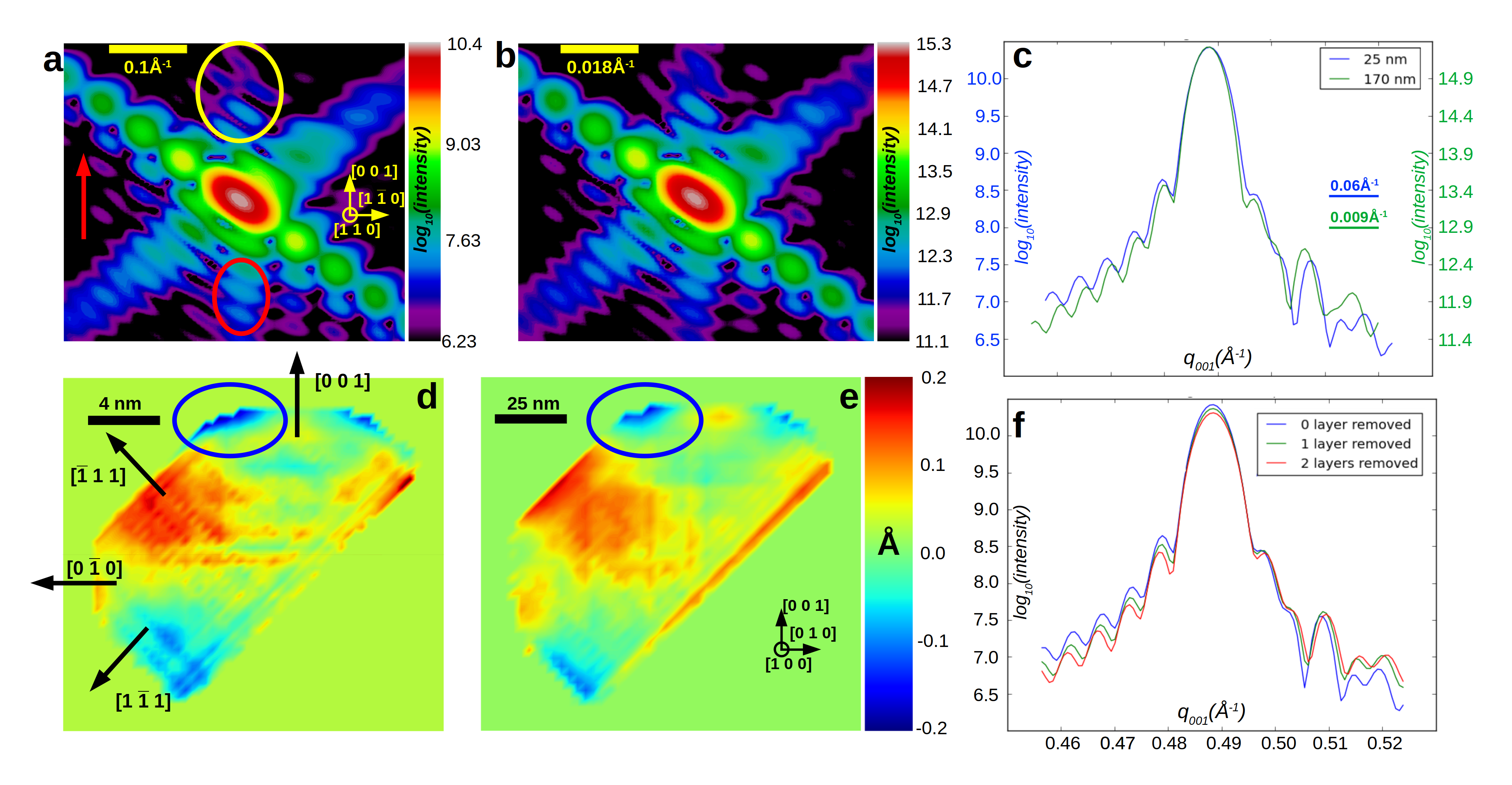}
\caption{\textit{Influence of the size of the NC on the calculated and the reconstructed \textbf{u$_{0 0 2}$} displacement field}. \textbf{a} Calculated CXD pattern for a 25 nm (\textbf{a}) and 170 nm (\textbf{b}) Au NC. \textbf{c} Intensity profile along the [0 0 1] direction for both NCs. The direction of the scattering vector \textbf{q} = \textbf{0 0 2} is indicated by a red arrow in Figure \textbf{a}. The extent of the RS over which the calculation is performed is indicated  by the yellow scale bar. Retrieved \textbf{u$_{0 0 2}$} for the 25 nm (\textbf{d}) and 170 nm (\textbf{e}) NCs. (\textbf{f}) Intensity profile along [0 0 1] for varying numbers of removed layers.}
\label{fig:size_effect_Au_twin}
\end{figure}

To capture size effects on the strain distribution, several free-standing Au NCs were modeled with varying radius from 25 nm to 170 nm (respectively 14.4 and 2.1 times smaller than the experimental NC). The energy minimization is performed on the full particle in its Wulff equilibrium shape. At the end of the relaxation, the NC is cut along its (1 $\bar 1$ 1) twin plane. Figures \ref{fig:size_effect_Au_twin}a-b show the calculated CXDPs for the 25 and 170 nm NCs. The calculation is performed over a reciprocal space volume inversely proportional to the NC size. The two CXDPs are extremely similar, with a slightly higher asymmetry of the Bragg peak for the smaller NC (see Fig. \ref{fig:size_effect_Au_twin}a). The redistribution of intensity from low to high scattering angle is clearly visible on both CXD patterns, but it is more pronounced for the smaller NC (see Fig. \ref{fig:size_effect_Au_twin}c), as larger surface distortions are observed on the smaller crystal. In both cases, it is more pronounced along the [0 0 1] direction undergoing the largest distortions for the \textbf{u$_{0 0 2}$} component of the displacement field.  

Figure \ref{fig:size_effect_Au_twin}f shows the contribution of the first few surface layers on the intensity scattered by the NCs by removing the first surface layers of the 25 nm NC. The overall shape of the Bragg peak is not dramatically affected but the intensity becomes more symmetric. A similar effect would be observed on the 170 nm particle, but less pronounced. 
Figures \ref{fig:size_effect_Au_twin}d-e show the retrieved \textbf{u$_{0 0 2}$} for the 25 and 170 nm NCs, respectively. Given the direction of the scattering vector, the negative displacement at the lower coordinated corner/edges bordering the (0 0 $\bar{1}$) facet corresponds to a compressive strain, while the positive displacement for the facet atoms corresponds to a tensile strain. This behavior is expected and consistent with previous observations.\cite{Huang2008,watari_differential_2011}
Regarding the size effects, apart from the larger contribution of the surface layers in the smaller crystal, the bulk retrieved displacement field appears to be relatively independent of the NC size. The surface strain decay depends on the facet size, \textit{e.g.} two crystals with a different size but the same ratio between their facets, \textit{i.e.} with the same equilibrium shape, exhibit an equivalent phase distribution. As also shown in Supplementary Figure 1, for a free standing particle, the 3D displacement field only depends on the NC shape, \textit{i.e.} the distribution of the surface area between its different families of facets. If the bulk displacement field, \textit{i.e.} the displacement field in the NC interior, appears to be independent of the NC size, what about the surface strain and displacement?

\begin{figure}[htb!]
\centering
\includegraphics[width=0.85\textwidth, angle=0]{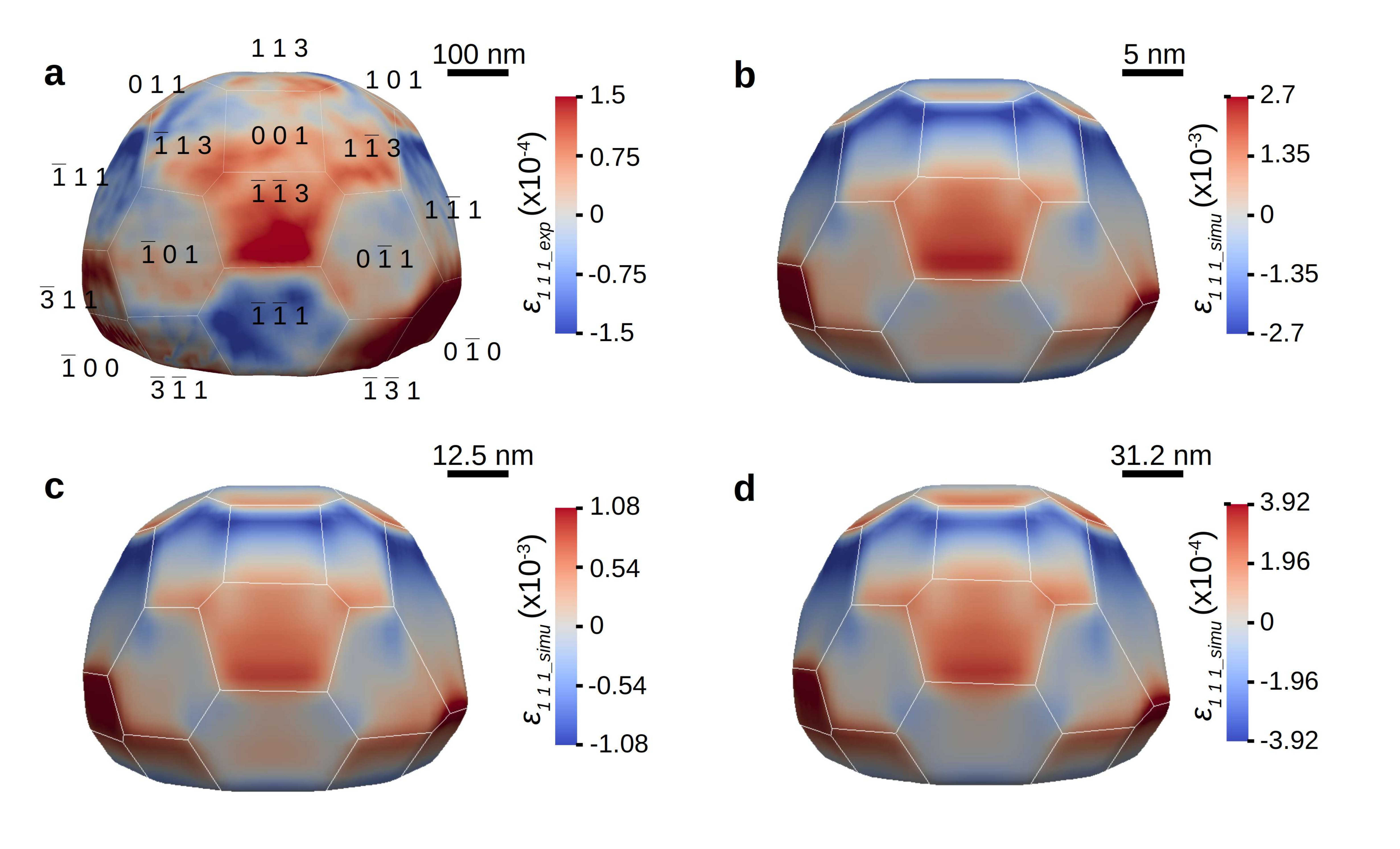}
\caption{\textit{Comparison of the surface strain between experiment and simulation for a dewetted Pt NC: size effect}. \textbf{a} Experimental $\epsilon_{111}$ strain field measured in Ar atmosphere for a 650 $\times$ 660 $\times$ 450 nm$^3$ NC (voxel size: 8.23 nm). \textbf{b-d} Simulated NCs with the same faceting relaxed by energy minimization. For each simulated nanocrystal(NC), an in-plane strain is applied to the interface plane to model the thermoelastic strain induced by the substrate. \textbf{b} 31.8 $\times$ 32.2 $\times$ 22.3 nm$^3$ NC, with $\epsilon_{in-plane}$ = -0.51$\%$ (voxel size: 0.61 nm). \textbf{c} 79.5 $\times$ 80.5 $\times$ 55.8 nm$^3$ NC, with $\epsilon_{in-plane}$ = -0.26$\%$ (voxel size: 1.22 nm). \textbf{c} 159 $\times$ 161 $\times$ 111.5 nm$^3$ NC, with $\epsilon_{in-plane}$ = -0.1$\%$  (voxel size: 3.05 nm). The potential from Foiles and al.\cite{Foiles1986} is used to model the interaction between atoms.}
\label{fig:size_effect_comparison}
\end{figure}

To illustrate this, we consider the particle named NC650. As shown in Figure \ref{fig:size_effect_comparison}a, this NC is highly faceted with four families of facets namely the \{1 1 1\}, \{1 1 0\}, \{1 0 0\} and \{1 1 3\} families. We measured the \textbf{u$_{1 1 1}$} component of the displacement field in an Ar atmosphere at 450 $^\circ$C, revealing different behaviors depending on the facet type. For instance, it appears clearly that the \{$\bar{1}$ $\bar{1}$ 3\}-type facets experience tensile strain along [111], while the \{$\bar{1}$ 1 1\}-type facets are in compression along [111]. In order to capture this peculiar strain distribution, the NC was modeled considering several potentials, sizes and boundary conditions. As seen in Figs. \ref{fig:size_effect_comparison}b-d, the experimental trends are very well reproduced in simulation, using the potential from Foiles \textit{et al.}\cite{Foiles1986}, independently of the size of the simulated NC. 
The agreement with the experimental data is slightly better for the larger simulated NC, for example, the compressive strain on the ($\bar{1}$ $\bar{1}$ 1) facet is captured for the 160 nm NC but not in the 32 nm NC, where this facet is almost in tension along the [111] direction. Nevertheless, the latter can still reproduce the experimental strain distribution quite accurately despite being 20 times smaller than the experimental NC. In order to achieve this result, one has to consider the effect of the interfacial strain, \textit{i.e.}, the experimental NC being in epitaxy with the sapphire substrate. 
As seen in Fig. \ref{fig:size_effect_comparison}, a compressive in-plane strain was imposed on the bottom ($\bar{1}$ $\bar{1}$ $\bar{1}$) surface, in contact with the substrate. The smaller the NC, the larger is the interfacial compressive strain to match the variation of the experimental strain. As shown in Fig. \ref{fig:size_effect_comparison} and Supplementary Figure 2, the magnitude of the interfacial strain that yields the best agreement with the experimental data roughly scales with the size of the NC. Based on Supplementary Figure 2a, we can therefore estimate that at 450$^\circ$C the experimental NC experiences a compressive strain of the order of -0.025 $\%$ with respect to its average heterogeneous strain. The same analysis, \textit{i.e.} the comparison between the strain or lattice displacement at the surface between experiment and simulation, as well as the extrapolation of the interfacial strain of the experimental NCs, has also been done for the NC300, Au twinned and Ni particles (see Supplementary Figures 2b, 3, 4, 5 and 6).

The last important point to consider here is the scaling of the magnitude of the surface strain with the size of the NC. We have seen (Fig. \ref{fig:size_effect_Au_twin} and Supplementary Figure 1) that the retrieved displacement field is mostly independent of the simulated NC size. The strain being the derivative of the displacement, the bulk strain scales with the size of the NC. This is also true to some extent for the surface strain as shown in Figures \ref{fig:size_effect_comparison}b-d, where the ratio between the voxel size and the NC size is kept constant and similar to the experimental one (see Supplementary Table 1). As a consequence, the surface strain mostly scales with the size of the NC. 
However, the large strain on the topmost surface layers (typically on the order of few 10$^{-2}$) is mostly independent of the NC size, implying that this is likely affected by the choice of the voxel size. This is illustrated in Figures \ref{fig:size_effect_comparison}b-d, where the voxel size is 0.61 nm and 3.05 nm for the 32 nm and 160 nm NC, respectively (same voxel size / NC size ratio). This means that the strain is averaged over a bit less than 2.7 atomic layers for the former and 13.5 atomic layers for the latter. The strain extrema for the 160 nm NC are five times lower than in the 32 nm NC, this number corresponds to both the ratio between their size and voxel size. This raises the question: what are the respective contributions of NC size and voxel size to surface strain?

\begin{figure}[htb!]
\centering
\includegraphics[width=0.99\textwidth, angle=0]{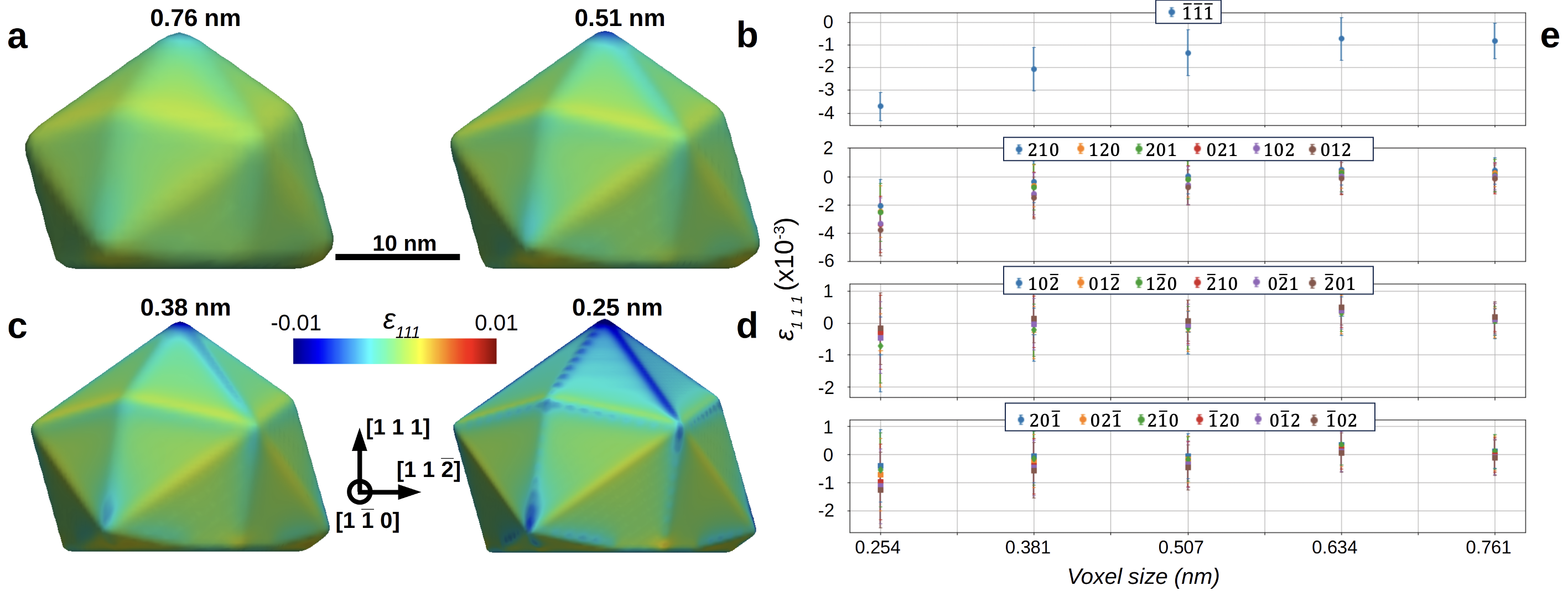}
\caption{\textit{Influence of the voxel size on the surface strain.} \textbf{a-d} Simulated $\epsilon_{111}$ strain component in a 21.8$\times$25.1$\times$19.4 nm$^3$ NC with a voxel size of \textbf{a} 0.76 nm, \textbf{b} 0.51 nm, \textbf{c} 0.38 nm and \textbf{d} 0.25 nm. The potential from Zhou \textit{et al.}\cite{Zhou2004} is used to model the interaction between atoms. \textbf{e} Average strain per facet as a function of the voxel size. }
\label{fig:surface_strain}
\end{figure}

Supplementary Figure 7a illustrates the evolution of surface strain as a function of NC size, showing that smaller particles exhibit greater surface strain. A similar trend is observed for voxel size as a function of NC size (Supplementary Figure 7b), with smaller voxel sizes corresponding to greater surface strain. As shown in Supplementary Figure 8, both NC size and voxel size significantly influence the surface strain values. To further investigate the contributions of NC size and voxel size to surface strain, we modelled a 22 nm Pt THH NC. As a reminder, the particle consists of 18 \{2 1 0\} facets and a ($\bar{1}$ $\bar{1}$ $\bar{1}$) interfacial plane. The free-standing NC was relaxed by energy minimization using the potential from Zhou \textit{et al.}\cite{Zhou2004}. Four different voxel sizes ranging from 0.254 nm to 0.761 nm were then selected to quantify the influence of the voxel size on the retrieved values of the $\epsilon_{111}$ strain component. 
As shown in Figures \ref{fig:surface_strain}(a-d), $\epsilon_{111}$ is strongly affected by the choice of the voxel size. Averaging over a larger number of atomic layers leads to a significant decrease of the strain maxima. This is further illustrated in Fig. \ref{fig:surface_strain}(e), which shows the average strain per facet as a function of the voxel size. The average surface strain shows a very clear dependence on the voxel size. For example, the average $\epsilon_{111}$ on the ($\bar{1}$ $\bar{1}$ $\bar{1}$) facets drops from -3.5 $\times$ 10$^{-3}$ for a 0.254 nm voxel size to -0.9 $\times$ 10$^{-3}$ for a 0.761 nm voxel size. Similar trends are also observed on the \{2 1 0\} facets. As shown in Supplementary Figure 9, the lattice displacement at the surface is also affected by the voxel size. Supplementary Figure 11 illustrates the influence of voxel size on the bulk voxel-averaged projected strain. As the strain variations are smoother and more gradual away from the free surfaces, the bulk strain is significantly less sensitive to the voxel size. 

Physical strain is an intrinsic property of the crystal and is independent of the voxel size. However, the strain derived from a voxelized displacement field represents a spatially averaged quantity whose value can depend on the voxel size when the underlying strain field is heterogeneous. The purpose of the voxel-size analysis is therefore not to suggest that the physical strain depends on the imaging resolution, but rather to quantify the effect of spatial averaging on the experimentally accessible projected strain.

\subsection*{Comparison between experiment and simulation: key parameters}

With some considerations in mind, in particular regarding the NC size and voxel size, we have seen that the experimental strain distribution can be accurately modeled using atomistic configurations, even when the size of the modeled NCs is much smaller than the experimental one. In the following sections, we will describe the most relevant parameters in order to reproduce the experimental strain distribution.

\subsubsection*{Choice of potential}

\begin{figure}[htb!]
\centering
\includegraphics[width=0.9\textwidth, angle=0]{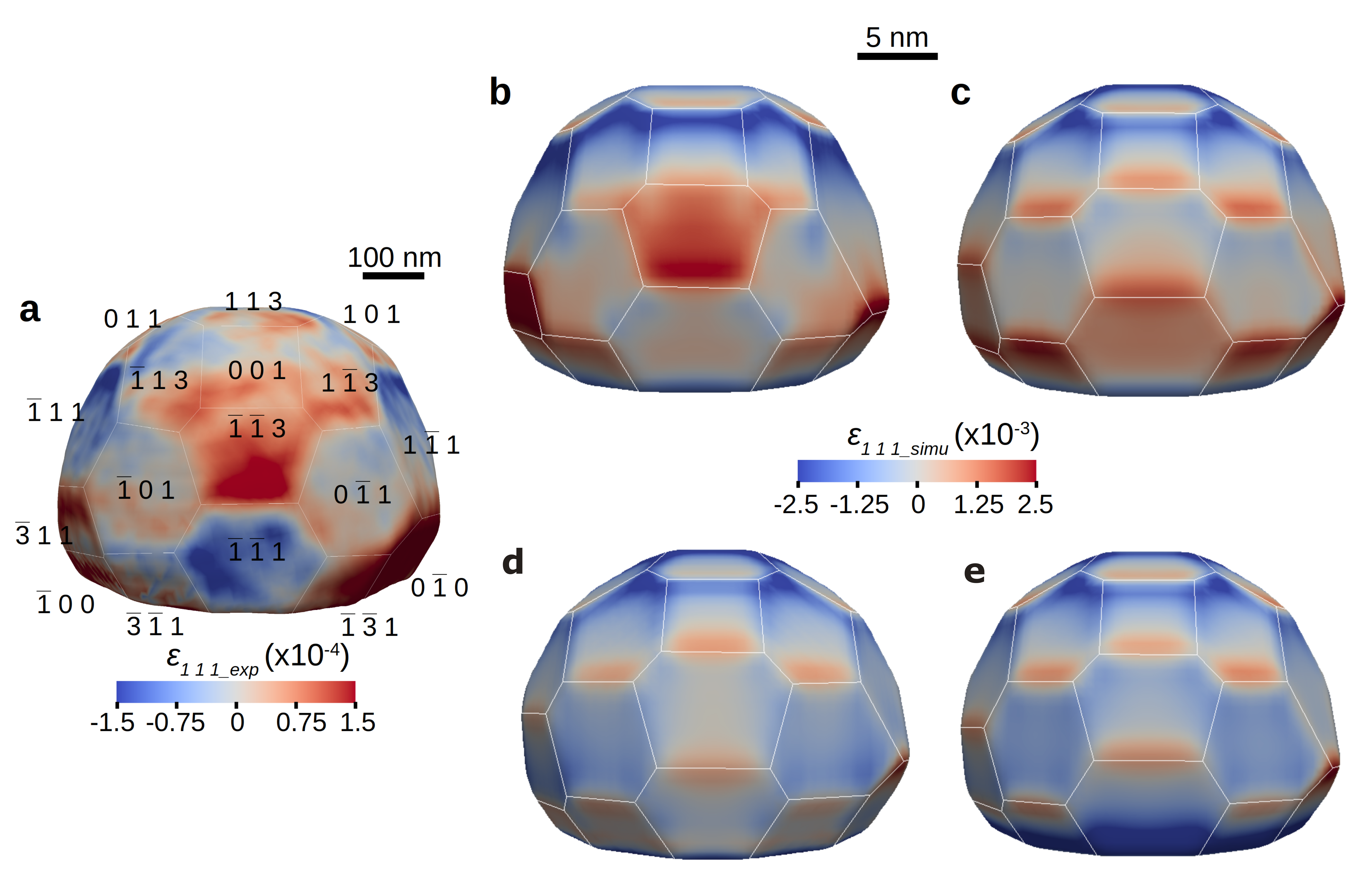}
\caption{\textit{Influence of the potential and the boundary conditions on the surface strain.} \textbf{a} Experimental $\epsilon_{111}$ strain field measured in an Ar atmosphere for NC650 (voxel size: 8.23 nm). \textbf{b-e} Simulated $\epsilon_{111}$ in a 31.8$\times$32.2$\times$22.3 nm$^3$ NC (voxel size: 0.61nm) for different potential and/or boundary conditions. \textbf{b} Foiles86 potential with $\epsilon_{in-plane}$ = -0.51\%. \textbf{c} Zhou04 potential with $\epsilon_{in-plane}$ = -0.51\%. \textbf{d} Zhou04 potential with $\epsilon_{in-plane}$ = +0.51\%. \textbf{e} Zhou04 potential for a free-standing NC.}
\label{fig:influence_bc_surface_strain}
\end{figure}

The interatomic potential has a large influence on the 3D strain distribution. We evaluated this influence by considering several interatomic potentials for Pt. NC650 was modelled using two different Pt EAM potentials named Foiles86 and Zhou04 in the following\cite{Foiles1986,Zhou2004}. Here we consider a ratio of 13.5 between the experimental voxel size and the simulated one (8.23 nm \textit{vs} 0.61 nm), while the ratio between the experimental size and the simulated one is slightly larger (650 nm radius \textit{vs} 32 nm radius, \textit{i.e.} 20). The influence of the potential is demonstrated in Figures \ref{fig:influence_bc_surface_strain}b-c, which show the $\epsilon_{111}$ strain distribution obtained from the Foiles86 (see Fig. \ref{fig:influence_bc_surface_strain}b) and the Zhou04 (see Fig. \ref{fig:influence_bc_surface_strain}c) potentials. In both cases, a -0.51\% in-plane biaxial compressive strain is applied to the bottom ($\bar{1}$ $\bar{1}$ $\bar{1}$) interfacial plane. The influence of the potential is well observed. If the same trends apply for the \{0 1 1\}, \{$\bar{1}$ 0 1\} or \{$\bar{1}$ 0 0\} facets, the strain distribution for the \{$\bar{1}$ $\bar{1}$ 3\} and \{1 1 $\bar{1}$\} facets is strongly potential dependent. This is particularly true for the ($\bar{1}$ $\bar{1}$ 3) and the ($\bar{1}$ $\bar{1}$ 1) facets, where the strain distribution simulated with the Zhou04 potential completely differs from the experimental one. In contrast, the simulated strain field with the Foiles86 potential is much more consistent with the experimental one (see Fig. \ref{fig:influence_bc_surface_strain}b.) 

The Foiles86 potential was developed specifically as an EAM description of the face-centered cubic (fcc) metals, including Pt. It was fitted to the sublimation energy, equilibrium lattice parameter, elastic constants and vacancy-formation energy, and tested against surface energies and surface geometries of low-index surfaces. Zhou04, by contrast, is a general EAM framework covering many metallic elements, designed with deposition, multilayers, defects and misfit dislocations in mind.
As shown in Fig. \ref{fig:influence_bc_surface_strain}, the two potentials predict markedly different strain states at the particle surface, despite yielding essentially the same bulk lattice constant. Since the Foiles86 potential was fitted to the elastic constants of Pt and validated against surface properties, it may provide a more realistic description of the stress–strain response and surface relaxation in the nanoparticle. This could explain why Foiles86 yields strain values that are in much better agreement with the experimental measurements at the particle surface.

In addition, a recent study of individual Pd nanocrystals by Atlan \textit{et al.} showed that the conventional EAM Foiles86 potential developed for fcc metals was unable to reproduce the experimentally measured surface strain of Pd nanoparticles \cite{atlan_probing_2025}. In that work, a machine-learning Atomic Cluster Expansion (ACE) potential specifically developed for the Pd–H system \cite{qamar_hydride_2026} was required to achieve quantitative agreement with the experimental measurements. This example illustrates that, even when an interatomic potential provides a satisfactory description of bulk properties, its transferability to nanoscale surfaces, defects, and hydrogen-induced strain cannot be assumed a priori.

More generally, this highlights the importance of experimental measurements for validating atomistic models and assessing their predictive capability at the nanoscale. In the present study, the BCDI measurements provide an independent experimental constraint on the simulated strain field, allowing the ability of different interatomic potentials to reproduce the experimentally observed nanoscale strain to be assessed.

A discussion on the choice of material and, more specifically, of the associated interatomic potential (EAM/MEAM), is provided in Supplementary Section 9.

\subsubsection*{Boundary conditions}

The boundary conditions are the third key parameter to accurately model the displacement and strain fields. For instance, the interfacial strain plays a major role in the strain distribution in the NC, as discussed previously. To evaluate the importance of this parameter, we applied different boundary conditions to the 32 nm NC (see Figures \ref{fig:influence_bc_surface_strain}c-e). From the simulated strain distributions, it is obvious that an in-plane tensile strain imposed on its bottom ($\bar{1}$ $\bar{1}$ $\bar{1}$) interfacial plane (see Fig. \ref{fig:influence_bc_surface_strain}d) or a free standing NC (see Fig. \ref{fig:influence_bc_surface_strain}e) do not correspond to the experimental conditions. This is particularly true for the case of the free-standing NC, where a strong compressive strain is observed at the NC interface. Moreover, the boundary conditions influence not only the surface strain but also the strain field in the whole NC. 

\begin{figure}[htb!]
\centering
\includegraphics[width=0.6
\textwidth,angle=0]{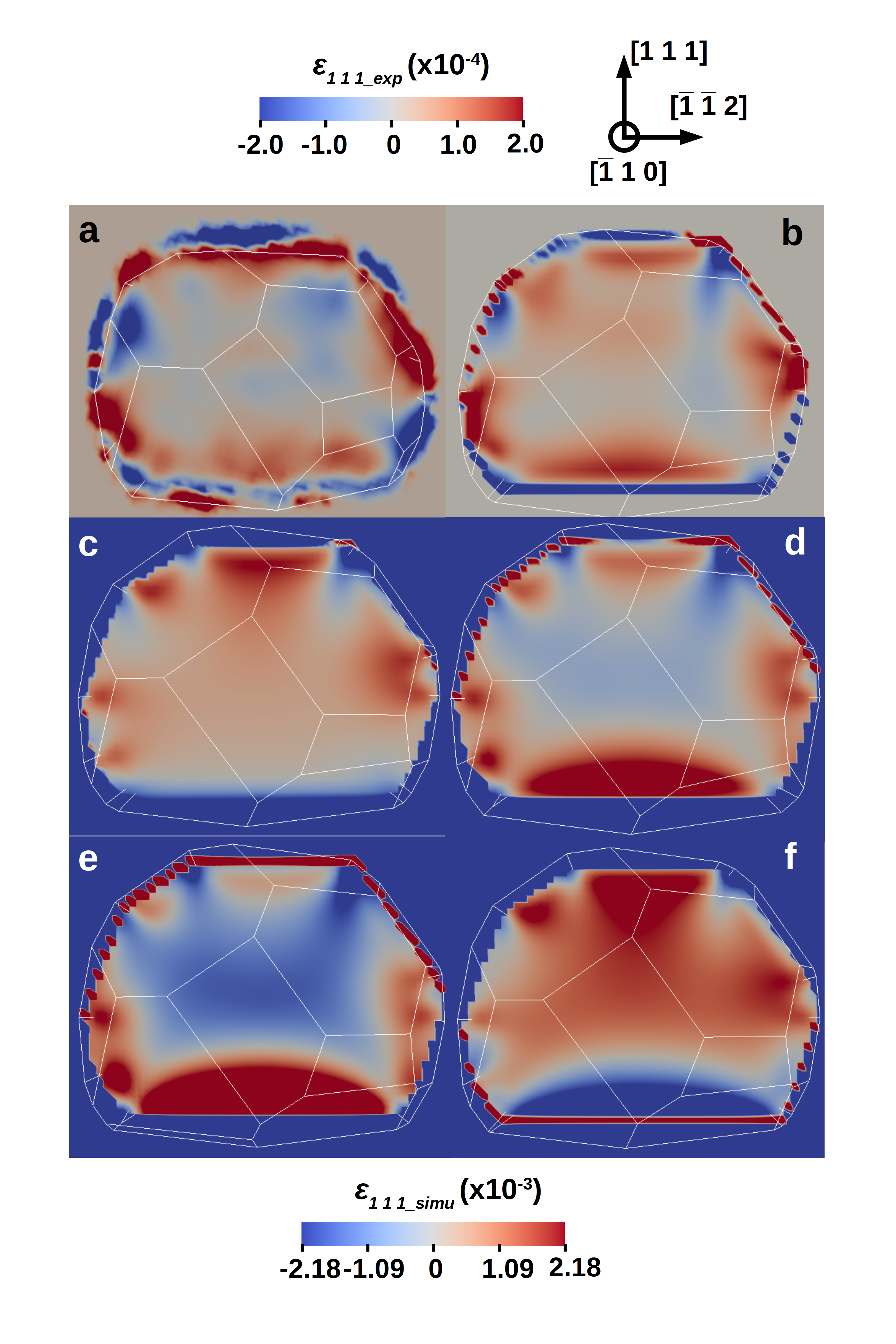}
\caption{\textit{Influence of the boundary conditions on the bulk strain.} \textbf{a} Slice of the experimental $\epsilon_{111}$ strain field measured in Ar atmosphere for NC300 (voxel size: 6.67 nm). \textbf{b-f} Simulated $\epsilon_{111}$ in a 32$\times$31$\times$23 nm$^3$ NC (voxel size: 0.61nm). \textbf{b} Foiles86 potential with $\epsilon_{in-plane}$ = -0.26\%. \textbf{c} Zhou04 potential with $\epsilon_{in-plane}$ = 0. \textbf{d} Zhou04 potential with $\epsilon_{in-plane}$ = -0.51\%. \textbf{e} Zhou04 potential with $\epsilon_{in-plane}$ = -1.02\% and \textbf{f} Zhou04 potential with $\epsilon_{in-plane}$ = 0.51\%.}
\label{fig:influence_bc_bulk_strain}
\end{figure}

This is illustrated in Figure \ref{fig:influence_bc_bulk_strain} by using NC300 as a reference. As shown in Fig. \ref{fig:influence_bc_bulk_strain}b, not only the surface strain but also the bulk strain field can be reasonably well reproduced when using the appropriate potential and boundary conditions. In contrast, Figures \ref{fig:influence_bc_bulk_strain}c-f demonstrate the long-range influence of the interfacial strain, which affects the strain distribution in the whole particle. This is particularly obvious when switching from an in-plane compressive strain (see Fig. \ref{fig:influence_bc_bulk_strain}e) to an in-plane tensile strain (see Fig. \ref{fig:influence_bc_bulk_strain}f). Based on the simulated data, it appears that a compressive in-plane tensile strain (resulting in a tensile $\epsilon_{111}$ out-of-plane strain due to Poisson's effect) with a magnitude of -0.26\% (see Fig. \ref{fig:influence_bc_bulk_strain}b) allows to obtain the best agreement with the experimental data. When scaled to the experimental NC size, this corresponds to an in-plane strain of 0.025\% consistent with that estimated in NC650.

Finally, as the boundary conditions influence the strain distribution in the real space data, one can wonder if the different sources of strain in the NC have a specific fingerprint on the reciprocal space (RS) data. The direct analysis of RS data can indeed be relevant for highly strained or highly defective nanocrystals, where phase retrieval algorithms can fail to converge, or for on-the-fly analysis of the microstructural evolution of NCs. 

\begin{figure}[htb!]
\centering
\includegraphics[width=0.8\textwidth,angle=0]{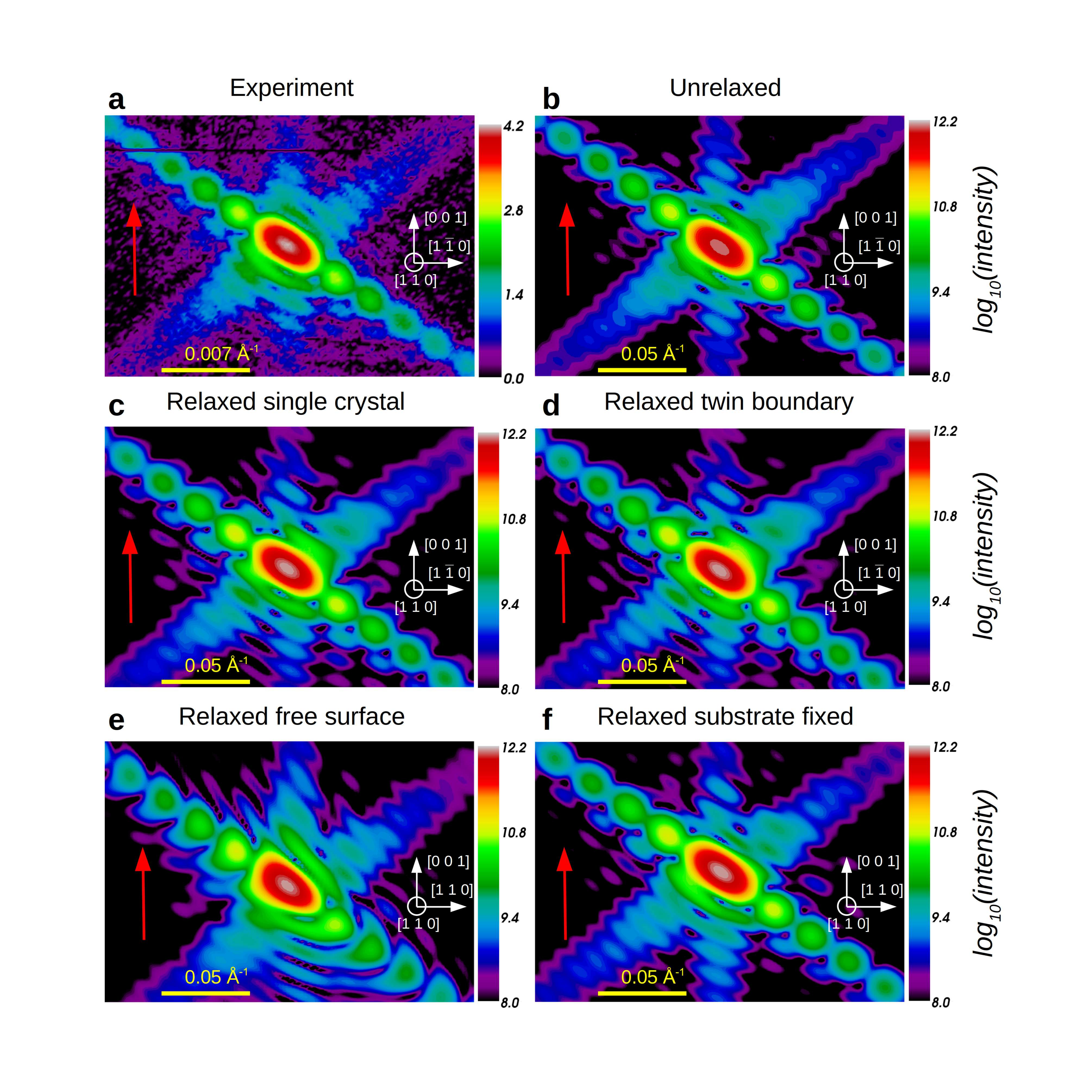}
\caption{ \textit{Influence of the boundary conditions on the reciprocal space data}. CXD patterns for \textbf{a} the experimental particle and \textbf{b-f} simulated particles. The simulated NCs have a radius of 50 nm (7.2 times smaller than the experimental NC). \textbf{b} CXD pattern calculated before relaxation (no strain). \textbf{c} Relaxed free-standing (no substrate strain) Wulff particle. \textbf{d} Relaxed free-standing twinned particle. \textbf{e} Relaxed free-standing with the twin boundary considered as a free-surface. \textbf{f} Relaxed Wulff particle constrained by an underlying substrate ($\epsilon_{in-plane}$ = 0.22\%). The direction of the scattering vector \textbf{q} = 0 0 2 is indicated by a red arrow. The extent of the RS over which the calculation is performed is indicated by the yellow scale bar.}
\label{fig:influence_bc_RS}
\end{figure}

This is illustrated on the Au twinned NC that was modeled with various boundary conditions (see Figure \ref{fig:influence_bc_RS}). The first case is an unrelaxed Wulff crystal: \textit{i.e.}, before energy minimization (Fig. \ref{fig:influence_bc_RS}b). The second NC is obtained by relaxing a single crystal Wulff crystal, which is cut along the ($\bar{1}$ 1 1) plane after energy minimization (see Fig. \ref{fig:influence_bc_RS}c). The third case is a twinned NC \textit{i.e.}, the ($\bar{1}$ 1 1) plane is a twin boundary, and the relaxation is performed on this twinned particle (Fig. \ref{fig:influence_bc_RS}d). These boundary conditions should give a good indication of the amount of strain generated by the twin boundary. Figure \ref{fig:influence_bc_RS}e is similar to Fig. \ref{fig:influence_bc_RS}b, except that the NC is cut along the ($\bar{1}$ 1 1) plane before energy minimization. In this case, the ($\bar{1}$ 1 1) plane is a free surface. Finally, Figure \ref{fig:influence_bc_RS}f aims at simulating the effect of an interfacial strain. A slight in-plane tensile strain ($\epsilon_{in-plane}$ = 0.22\%) is imposed to the (0 0 1) bottom facet of the Wulff single crystal in contact with the substrate. The fingerprint of the strain induced by the boundary conditions is clear in the CXDPs. 
The different sources of strain in the experimental NC, \textit{i.e.} the relaxation of the free surfaces, the interfacial strain and the strain induced by the twin boundary, produce a clear asymmetry in the diffraction pattern. Similarly to the simulated NCs, this asymmetry is along the [0 0 1] direction, which is also the direction of the scattering vector (Fig. \ref{fig:influence_bc_RS}a). In contrast, the intensity scattered by the strain-free unrelaxed crystal (Fig. \ref{fig:influence_bc_RS}b) is perfectly centrosymmetric and fails to capture the experimental intensity distribution. The truncated Wulff and twinned NCs produce a very similar CXDP (Figs. \ref{fig:influence_bc_RS}c-d). In both cases, the shape of the Bragg peak is strongly affected by the relaxation of the free-surfaces. The Bragg peak becomes asymmetric, and the periodicity of the fringes along the [1 $\bar{1}$ 1] direction is altered, especially at low scattering angles. The signature of the strain induced by the twin boundary is far from obvious, except from slight variations of intensities; the calculated diffraction patterns is almost indistinguishable from its Wulff counterpart. This is not a surprising result, considering that a twin boundary is a coherent interface and therefore not expected to generate strain. 
As illustrated in Fig. \ref{fig:influence_bc_RS}e, this is a completely different story when the ($\bar{1}$ 1 1) plane is a free surface. The strain induced by the relaxation of the ($\bar{1}$ 1 1) facet gives rise to large distortions of the Bragg peak but also distortions of the fringes along the [$\bar{1}$ 1 1] direction, \textit{i.e.} perpendicular to the ($\bar{1}$ 1 1) facet. These large distortions are not visible in the experimental CXDP confirming that the ($\bar{1}$ 1 1) plane is indeed a twin boundary.
Similarly to the NC300 and NC650 particles, the best agreement with the experimental data is obtained when the NC is constrained by an underlying substrate (Fig. \ref{fig:influence_bc_RS}f). Several features such as the shape of the Bragg peak and the asymmetry along the [0 0 1] direction are well reproduced. Similarly to our observations on the NC300 and NC650 particles, the amount of interfacial in-plane strain required to get the best agreement with the experimental data depends on the size of the simulated NC. A 0.9\%, 0.5\% and 0.3\% was applied for a 25 nm, 50 nm and 75 nm NC respectively. When extrapolating to the experimental size of 360 nm, this gives an in-plane tensile strain of 0.06\%.

\subsubsection*{Shape effect / faceting}

\begin{figure}[htb!]
\centering
\includegraphics[width=0.8\textwidth,angle=0]{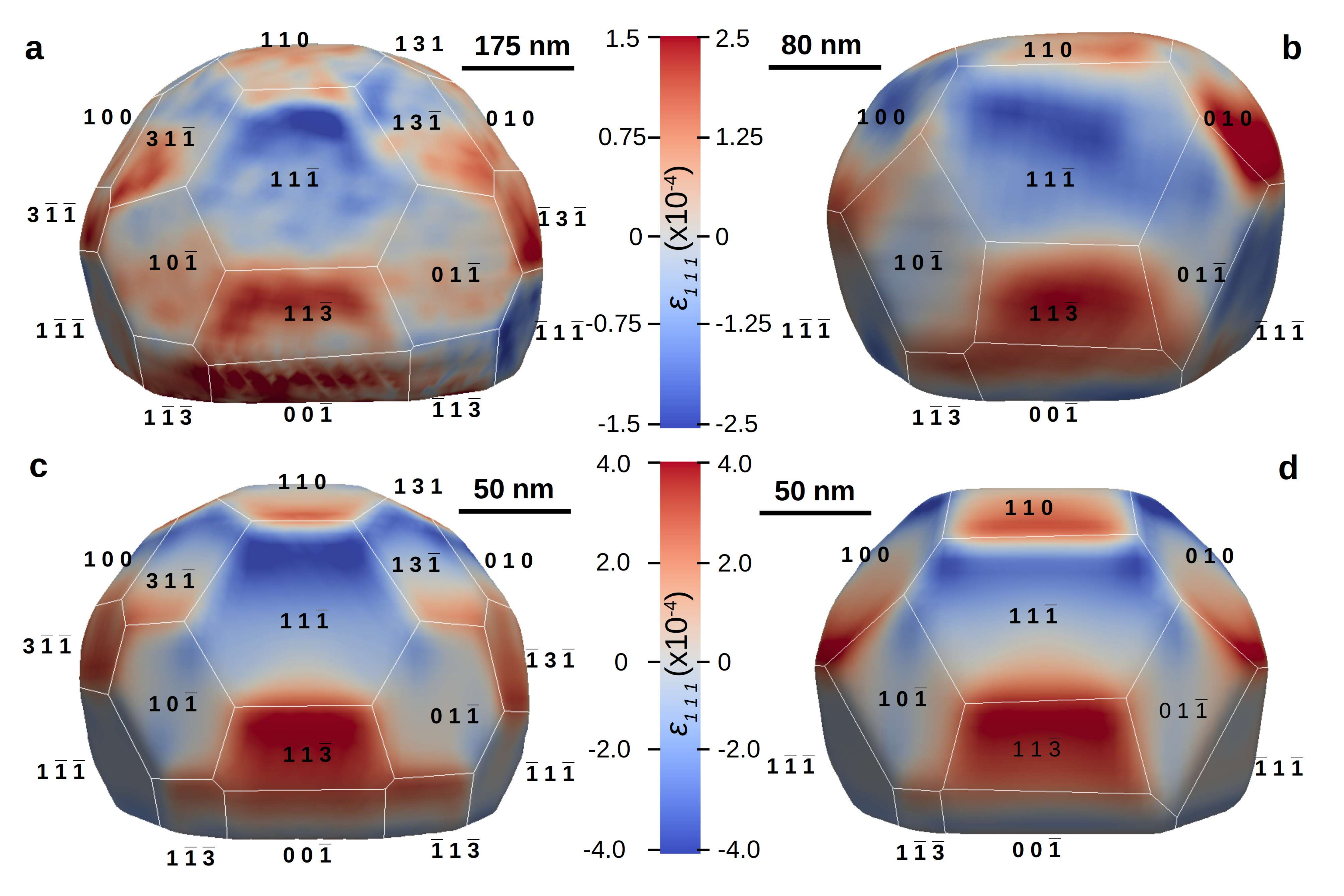}
\caption{ \textit{Influence of the NC shape and faceting on the surface strain.} \textbf{a} Experimental $\epsilon_{111}$ strain field measured in Ar atmosphere for NC650 (voxel size: 8.23 nm). \textbf{b} Experimental $\epsilon_{111}$ strain field measured in Ar atmosphere for NC300 (voxel size: 6.67 nm). \textbf{c} Simulated NC650 particle (size: 199 x 201 x 140 nm$^3$, voxel size: 4.12 nm). \textbf{d} Simulated NC300 particle (size: 202 x 198 x 142 nm$^3$, voxel size: 4.12 nm).}
\label{fig:shape_effect}
\end{figure}

The ability to reproduce the experimental shape and faceting of a NC accurately is another relevant parameter to consider, if one wants to achieve the best possible agreement with the experimental data. We have presented the different approaches to model faithfully the experimental shape of a particle in the ``modeling" subsection. The surface relaxation depends not only on the facet type but also on the relative surface area of the different facets. Highly inhomogeneous strain distribution over different facets can be attributed to: (1) the difference in surface stresses of the different facets, (2) the elastic anisotropy of the material considered and (3) the elastic singularities at the facet edges and corners. 
The influence of the surface termination can be understood by comparing the NC300 and NC650 particles. Both are Pt particles, with roughly the same interfacial strain imposed by their Al$_2$O$_3$ substrate. However they differ in several aspects: NC650 is significantly larger than NC300, and their shape/faceting is different. NC650 is more faceted, with a larger number of \{1 1 3\} facets (20 in NC650 \textit{vs} 9 in NC300). We have seen that the displacement and strain fields are weakly affected by size effects, hence, the main difference in the strain distribution can be ascribed to the different faceting (see Fig. \ref{fig:size_effect_Au_twin} and Supplementary Figure 1).
As shown in Figure \ref{fig:shape_effect}, the surface strain state is indeed modified by the presence of additional \{1 1 3\} facets in NC650 compared to NC300 (see Figs. \ref{fig:shape_effect}a and \ref{fig:shape_effect}b). However, the strain distribution remains relatively equivalent for the two NC geometries. This is probably due to the fact that both \{0 0 1\} and \{1 1 3\} facets tend to go into tension during relaxation. 
This surface strain state is well captured in the simulation. Reproducing the experimental faceting/morphology gives a better agreement with the experimental data for both NC650 (see Fig. \ref{fig:shape_effect}c) and NC300 (see Fig. \ref{fig:shape_effect}d).

\section*{Discussion}

Several parameters were found to strongly influence the simulated strain distribution, including the boundary conditions (\textit{e.g.} interfacial strain imposed by the support), the choice of interatomic potential, the particle shape and faceting, and the particle and voxel sizes. Their relative importance depends on the system under study. It is worth noting that in highly strained systems, the strain imposed by the substrate often becomes the dominant factor. This explains why different fcc materials can exhibit relatively similar strain distributions in highly strained NCs.

Experimentally, the choice of the isosurface for the retrieved Bragg electron density is critical when plotting surface strain and comparing with simulations. As illustrated in Supplementary Figure 13, maintaining a consistent criterion for selecting the isosurface value is highly recommended. This consistency is essential for extracting reliable quantitative information about surface strain and displacement, especially when tracking their evolution under external stimuli such as chemical reactions or mechanical loading.

Simulated data can aid in the interpretation of  experimental results by allowing the estimation of interfacial strain between the particle and the substrate through numerical tuning. This approach enables the estimation of thermoelastic strain, helping to disentangle thermal contributions from the measured strain. For a supported particle at varying temperatures, strain differences arise from mismatched coefficients of thermal expansion between the particle and its substrate. By subtracting the thermal strain at different temperatures, it becomes possible to isolate catalytic strain effects, such as those induced by atomic or molecular adsorption, absorption, desorption, and related processes.

Simulated data can also help in the determination of the 3D displacement field and the full 3D strain tensor. It is often difficult and/or time-consuming to measure multiple reflections during \textit{in situ} and \textit{operando} BCDI measurements\cite{ulvestad_situ_2016,kim_active_2018,passos_three-dimensional_2020}. At least three non-coplanar Bragg reflections are necessary to recover the full strain tensor\cite{newton_three-dimensional_2010}. When only a single reflection is measured, only the strain component projected along the corresponding scattering vector can be experimentally accessed, and additional assumptions are often required to relate the measured strain to the underlying physical or chemical processes. For example, Refs.~\cite{carnis_facet-dependent_2021,kim_single_nodate} assume that surface relaxation occurs along the facet normal, implying no strain variation within the facet plane. This assumption may not adequately describe faceted nanocrystals, where significant in-plane strain variations can occur. Atomistic simulations provide a complete three-dimensional displacement and strain field and therefore be used to constrain and validate the atomistic model. When the simulated projected strain is consistent with the experimental measurement, the remaining components of the simulated field can provide a model-based estimate of the full three-dimensional displacement field and strain tensor. This approach can help guide the interpretation of the experimentally inaccessible components and reduce the need for simplifying assumptions, while remaining dependent on the accuracy of the underlying atomistic model. For example, in the study from Chatelier \textit{et al.} \cite{chatelier_unveiling_2024}, the core size and morphology could already be identified from the \textbf{111} reflection alone. This information was sufficient to construct and relax an atomistic model constrained by the experimentally measured strain component along the [111] direction. The resulting simulated strain tensor was subsequently found to be consistent with the experimentally reconstructed strain tensor obtained from the multi-Bragg measurement. This example illustrates that a single Bragg reflection can provide sufficient experimental information to constrain an atomistic model, while additional Bragg reflections can subsequently provide an independent validation of the model-derived three-dimensional strain tensor.

At the atomistic level, key processes such as molecule adsorption and catalytic dissociation need thorough investigation. While strain variations correlate with adsorption, they alone cannot directly identify adsorbed species or fully describe adsorption. To address this, BCDI studies should be paired with computational techniques like molecular statics (MS), molecular dynamics (MD), Density functional theory (DFT), or Finite Element Analysis (FEA). Simulation is crucial to interpreting \textit{in situ} and \textit{operando} x-ray results, connecting atomic structures and strains from BCDI with electronic structures and adsorbed molecules. Reactive molecular dynamics (RMD) allows to make the connection to surface/chemical sensitivity\cite{kim_active_2018}. Recent BCDI studies have adopted this multidisciplinary approach. RMD and FEA linked hydroxyl ion chemisorption with strain generation, corroborating BCDI observations\cite{ulvestad_situ_2016}. Kim \textit{\textit{et al.}} used FEA and RMD to demonstrate methane adsorption at Pt edges, causing significant displacement fields\cite{kim_active_2018}. We used DFT calculations to show how CO adsorption affects Pt surface interfacial energy, explaining twin migration observed with BCDI\cite{carnis_twin_2021}. Additionally, MS-calculated strain distributions in Pt NCs have aligned well with our BCDI data\cite{dupraz_imaging_2022,Atlan2023}. However, these methods present challenges: DFT is effective for small systems ($\sim$1000 atoms), and RMD, while offering deeper insights, is computationally intensive. Classical MD simulations, using reactive force fields like ReaxFF\cite{senftlereaxff2016}, allow larger system sizes but are complex to parameterize. The advent of machine learning has opened new horizons in the field of interatomic potentials, with the use of AI-developed atomistic potentials. As an example, FLARE++ (Fast Learning of Atomistic Rare Events) is a Bayesian ML method for training reactive many-body force fields during MD simulations\cite{vandermause_active_2022,johansson_micron-scale_2022}. FLARE has already demonstrated success in modeling heterogeneous hydrogen-platinum catalysis, achieving training speeds twice as fast as ReaxFF\cite{vandermause_active_2022}. Scaling benchmarks were performed using real-application MD of the H$_2$/Pt(111) heterogeneous catalysis, with simulations reaching 0.5 trillion atoms on 4556 GPU nodes.  AI-developed atomistic potentials have emerged as a compromise in terms of accuracy and computational efficiency. The expected structure-sensitive scaling relations will facilitate structural analysis of NCs. MS/MD will model various sources of strain, such as interface mismatch, thermoelastic strain, and surface relaxation, which are vital for understanding nanocrystal properties.

\section*{Conclusion}

We have presented a combined experimental and numerical approach that enables direct comparison between experimental and simulated 3D displacement and strain fields. The simulation pipeline relies on the use of realistic interatomic potentials which allows to capture the different sources of strain in the NCs: relaxation from surfaces, crystal defects like twin boundaries, interfacial strain imposed by the substrate. We also evidenced that quantitative information can be extracted from the simulation, even when the simulated NCs are much smaller than the experimental one. Such information is extremely valuable in order to understand and interpret the experimental data. Moreover, the experimentally accessible projected strain component can therefore be used to constrain and validate the atomistic model. When the simulated projected strain is consistent with the experimental measurement, the remaining components of the simulated field can provide a simulation-based prediction of the full three-dimensional displacement field and strain tensor. This ability to model 3D strain distribution in NCs allows a better understanding of their strain distributions. It also opens new avenues for strain engineering of NCs to enhance dramatically the physical/chemical (mechanical, optical or catalytic) properties of nano-objects.

\newpage

\section*{Methods}

\subsection*{Sample growth}
Pt tetrahexahedral (THH) particles were synthesized on glassy carbon (GC) electrodes by a square-wave-potential method with a saturated calomel reference electrode (SCE) and a Pt foil counter electrode in 2mM H$_2$PtCl$_6$ and 0.1M H$_2$SO$_4$ electrolyte following the procedure described in Ref.\cite{tian_synthesis_2007}. The GC electrode is first subjected to a potential of +1.20 V for 2 s to clean the surface and then −0.35V for 60ms to create Pt nuclei. The Pt nuclei grows into THH particles by applying a square-wave-potential between +0.04 V and +1.09 V at 100 Hz for 10 min.

Pt nanocrystals were prepared by the solid-state dewetting of a 30-nm thin Pt film for 24 hours at 1100$^\circ$C in air\cite{li_continuous_2020}. The Pt film was deposited on $\alpha$-Al$_2$O$_3$ (sapphire) with an electron beam evaporator. The Pt nanocrystals have their \textit{c}-axis oriented along the [111] direction normal to the (0001) sapphire substrate. A standard photolithography method was employed to prepare a patterned layer of photoresist on sapphire prior to the electron beam evaporation of Pt. The lithographic processing route ensured that a number of dewetted Pt particles are well-separated from their neighbors and that only one crystallite is irradiated by the incoming x-ray beam. The particle size ranges from 100 nm to 700 nm.

Finally, Au nanocrystals were also prepared by dewetting a 20-nm thin Pt film on an `epi-ready' \textit{c}-plane oriented sapphire substrate. The dewetting of the thin film was achieved by heating during 10 hours at 1100$^\circ$C in air, above the gold melting point, resulting in liquid-state dewetting. This temperature is reached with a fast heating rate of 50$^\circ$C. This process results in the formation of highly faceted particles with diameter varying between 200 and 800 nm and separated by a typical distance of \SI{2}{\micro\metre}.

\subsection*{Bragg coherent diffraction imaging.} The BCDI experiment were performed in several synchrotron facilities. 

The Pt  (THH) NCs were measured at the ID01 beamline\cite{Leake2019} of the ESRF synchrotron. The required beam size was obtained with a Kirkpatrick-Baez mirror, which focused the beam down to $\simeq$ 300 nm (horizontal) $\times$  165 nm (vertical) full width at half maximum, as determined by the ptychographic reconstruction of the probe using a Siemens star. The sample was positioned out of the focus of the beam to ensure the full illumination of a single nanocrystal by the beam. A coherent portion of the beam was selected with high precision slits by matching their horizontal and vertical gaps with the transverse coherence lengths of the beamline: \SI{200}{\micro\metre}  (vertically) and \SI{60}{\micro\metre}  (horizontally). The intensity distribution around the \textbf{111} Pt reflection was measured in a vertical coplanar diffraction geometry. The BCDI experiment was performed at a beam energy of 9 keV. The diffracted beam was recorded with a 2D MAXIPIX\cite{Ponchut_2011} photon-counting detector positioned on the detector arm at a distance of 0.5 m. The detector distance as well as the rocking angle increment were chosen in order to ensure the oversampling of the interference fringes. A typical counting time was 1 second per angle, to get good resolution, while preserving the stability of the particle. The sample was mounted on a Physik Instrumente Mars xyz piezoelectric stage with a lateral stroke of  \SI{100}{\micro\metre}  and a resolution of 2 nm, sitting on a hexapod that was mounted on a (3+2 circles) goniometer. 

For the dewetted Pt NCs, the measurements were performed at a beam energy of 8 keV (wavelength of 1.55 \AA) at the P10 beamline of the PETRA III synchrotron at DESY; \textit{X}, \textit{Y} and \textit{Z} being along the incident beam (downstream), outboard and vertically upward, respectively. The beam size was focused down to \SI{0.9}{\micro\metre} (vertically) $\times$ \SI{1.1}{\micro\metre} (horizontally) using Be compound refractive lenses. The sample was mounted in a dedicated water-cooled gas-flow chamber with the substrate surface oriented in the horizontal plane on a high-precision (\SI{1}{\micro\meter}) XYZ-stage that was mounted on a 6-circle Huber diffractometer. The diffracted beam was recorded with a 2D EIGER X4M photon-counting detector (2070x2167 pixels with a pixel size of 75 $\times$ \SI{75}{\micro\meter}) positioned on the detector arm at a distance of 1.839 m. We measured the \textbf{111} Pt Bragg reflection in three-dimensions by rotating the particle around the Bragg angle (20$^{\circ}$) through 3$^{\circ}$, in steps of 0.012$^{\circ}$. The detector was positioned at an out-of-plane angle of 39.26$^{\circ}$. 

Finally, the Au twinned NC was measured at the I13-1 beamline of the Diamond light source. Coherent X-rays of 9.7 keV were focused onto the sample using Kirkpatrick-Baez mirrors. The beam size was approximately \SI{8}{\micro\metre} (vertically) $\times$ \SI{6}{\micro\metre} (horizontally) on the sample. Despite the large beam size and low separation between islands, it was possible to isolate a crystal with a [0 0 1] out-of plane orientation whose occurrence is less frequent than the [1 1 1]. The \textbf{002} Bragg reflection of an individual gold island was measured in specular geometry, corresponding to a Bragg angle $\theta$ of 18.2° at 9.7 keV. The diffracted intensity was recorded using a 516 × 516 pixel MAXIPIX detector, positioned 0.945 meters downstream from the sample. This set-up gives a resolution of 2 $\times$ 10$^{-4}$ \AA$^{−1}$ in reciprocal space. Three-dimensional maps of the Bragg reflection were collected by rocking the sample over 1$^{\circ}$ ($\delta$q = 1 nm$^{-1}$) with steps of 0.005$^{\circ}$ and a 2 s exposure time per point. This procedure was repeated twice, and the 3D CXD patterns were summed together to increase the dynamical range.  

\subsection*{Phase retrieval algorithms} The reconstructed Bragg electron density and phase were obtained using the PyNX package\cite{favre-nicolin_pynx_2020}. Phase retrieval was carried out on the raw diffracted intensity data. The initial support, which is the constraint in direct space, was estimated from the auto-correlation of the diffraction intensity. A series of 1400 Relaxed Averaged Alternating Reflections (RAAR\cite{luke_relaxed_2004}) plus 300 Error-Reduction (ER\cite{gerchberg_practical_1972,fienup_reconstruction_1978}) steps, including shrink wrap algorithm every 20 iterations\cite{marchesini_x-ray_2003}, were used. A support was built from the best reconstructed object. Afterwards, the support was fixed during the first 20 iterations and then let free, while reapplying a series of 600 Hybrid Input Output (HIO\cite{Fienup:82}) followed by 900 Relaxed Averaged Alternating Reflections plus 300 Error-Reduction steps, the shrink wrap algorithm was applied every 20 iterations. The phasing process included a partial coherence algorithm to account for the partially incoherent incoming wave front\cite{clark_high-resolution_2012}. To ensure the best reconstruction possible, we kept only the best 50 reconstructions (with lowest free Log-Likelihood\cite{favre-nicolin_free_2019}) from 300 with random phase start and performed the decomposition into modes\cite{favre-nicolin_free_2019}. The reconstruction was then corrected for refraction using the bcdi package\cite{bcdi_2019}. After removing the phase ramp and phase offset (calculated at the center of mass of the support), the data was finally interpolated onto an orthogonal grid for ease of visualisation. 

\subsection*{Facet analysis.} We have used the Facet Analyser plugin\cite{grothausmann_facet_nodate} of the ParaView software, which is an automated 3D facet recognition algorithm that allows to detect the voxels at the surface of the particles and to index their facets by tuning parameters like sample size, angle uncertainty, splat radius or minimum relative facet size\cite{grothausmann_automated_2012}. The algorithm is based on the analysis of the probability distributions of the orientations of triangle normals of mesh representations of the particles. From the output list (voxels and associated global orientation) of the facet recognition algorithm, we have developed a Python script to determine the \textit{hkl} Miller indices of each facet as well as their average lattice displacement, strain and associated standard deviation.

\section*{Data availability}

The data supporting the findings of this work are available from the corresponding author on reasonable request.

\bibliography{sample}

@article{jianjun_atomistic_2013,
	title = {Atomistic {Deformation} {Mechanisms} in {Copper} {Nanoparticles}},
	volume = {10},
	doi = {10.1166/jctn.2013.3201},
	journal = {Journal of Computational and Theoretical Nanoscience},
	author = {Jianjun, Bian and Wang, Gangfeng},
	month = sep,
	year = {2013},
	pages = {2299--2303},
}

@article{erbi_tuning_2023,
	title = {Tuning {Elastic} {Properties} of {Metallic} {Nanoparticles} by {Shape} {Controlling}: {From} {Atomistic} to {Continuous} {Models}},
	volume = {19},
	copyright = {© 2023 Wiley-VCH GmbH},
	issn = {1613-6829},
	shorttitle = {Tuning {Elastic} {Properties} of {Metallic} {Nanoparticles} by {Shape} {Controlling}},
	url = {https://onlinelibrary.wiley.com/doi/abs/10.1002/smll.202302116},
	doi = {10.1002/smll.202302116},
	language = {en},
	number = {47},
	urldate = {2025-01-02},
	journal = {Small},
	author = {Erbì, Matteo and Amara, Hakim and Gatti, Riccardo},
	year = {2023},
	note = {\_eprint: https://onlinelibrary.wiley.com/doi/pdf/10.1002/smll.202302116},
	pages = {2302116},
}

@article{amodeo_modeling_2021,
	title = {Modeling the mechanical properties of nanoparticles: a review},
	volume = {22},
	issn = {1878-1535},
	shorttitle = {Modeling the mechanical properties of nanoparticles},
	url = {https://comptes-rendus.academie-sciences.fr/physique/articles/10.5802/crphys.70/?utm_source=chatgpt.com},
	doi = {10.5802/crphys.70},
	language = {fr},
	number = {S3},
	urldate = {2025-01-02},
	journal = {Comptes Rendus. Physique},
	author = {Amodeo, Jonathan and Pizzagalli, Laurent},
	year = {2021},
	pages = {35--66},
}

@article{li_atomistic_2015,
	title = {Atomistic modelling of deformation and failure mechanisms in nanostructured materials},
	volume = {2},
	issn = {2095-5138},
	url = {https://doi.org/10.1093/nsr/nwu049},
	doi = {10.1093/nsr/nwu049},
	number = {2},
	urldate = {2025-01-02},
	journal = {National Science Review},
	author = {Li, Xiaoyan and Gao, Huajian},
	month = jun,
	year = {2015},
	pages = {133--136},
}

@article{reischl_atomistic_2017,
	title = {Atomistic simulation of the measurement of mechanical properties of gold nanorods by {AFM}},
	volume = {7},
	issn = {2045-2322},
	url = {https://www.ncbi.nlm.nih.gov/pmc/articles/PMC5701227/},
	doi = {10.1038/s41598-017-16460-9},
	urldate = {2025-01-02},
	journal = {Sci Rep},
	author = {Reischl, Bernhard and Rohl, Andrew L. and Kuronen, Antti and Nordlund, Kai},
	month = nov,
	year = {2017},
	pmid = {29176635},
	pmcid = {PMC5701227},
	pages = {16257},
}

@article{wang_direct_2016,
	title = {Direct and continuous strain control of catalysts with tunable battery electrode materials},
	volume = {354},
	issn = {0036-8075, 1095-9203},
	url = {http://www.sciencemag.org/lookup/doi/10.1126/science.aaf7680},
	doi = {10.1126/science.aaf7680},
	language = {en},
	number = {6315},
	urldate = {2018-09-20},
	journal = {Science},
	author = {Wang, Haotian and Xu, Shicheng and Tsai, Charlie and Li, Yuzhang and Liu, Chong and Zhao, Jie and Liu, Yayuan and Yuan, Hongyuan and Abild-Pedersen, Frank and Prinz, Fritz B. and Nørskov, Jens K. and Cui, Yi},
	month = nov,
	year = {2016},
	pages = {1031--1036},
}

@article{desjonqueres_surface_1979,
	title = {Surface relaxation and electronic structure of {Mo} and {W} (100)},
	volume = {40},
	issn = {0302-072X, 2777-3434},
	url = {http://dx.doi.org/10.1051/jphyslet:019790040012024900},
	doi = {10.1051/jphyslet:019790040012024900},
	language = {en},
	number = {12},
	urldate = {2025-01-02},
	journal = {J. Phyique Lett.},
	author = {Desjonquères, M. C.},
	month = jun,
	year = {1979},
	note = {Publisher: Les Editions de Physique},
	pages = {249--252},
}

@article{francis_mechanical_2015,
	title = {Mechanical work makes important contributions to surface chemistry at steps},
	volume = {6},
	copyright = {2015 The Author(s)},
	issn = {2041-1723},
	url = {https://www.nature.com/articles/ncomms7261},
	doi = {10.1038/ncomms7261},
	language = {en},
	number = {1},
	urldate = {2025-01-02},
	journal = {Nat Commun},
	author = {Francis, M. F. and Curtin, W. A.},
	month = feb,
	year = {2015},
	note = {Publisher: Nature Publishing Group},
	pages = {6261},
}

@article{yaqoob_recent_2020,
	title = {Recent {Advances} in {Metal} {Decorated} {Nanomaterials} and {Their} {Various} {Biological} {Applications}: {A} {Review}},
	volume = {8},
	issn = {2296-2646},
	shorttitle = {Recent {Advances} in {Metal} {Decorated} {Nanomaterials} and {Their} {Various} {Biological} {Applications}},
	url = {https://www.ncbi.nlm.nih.gov/pmc/articles/PMC7248377/},
	doi = {10.3389/fchem.2020.00341},
	urldate = {2025-01-02},
	journal = {Front Chem},
	author = {Yaqoob, Asim Ali and Ahmad, Hilal and Parveen, Tabassum and Ahmad, Akil and Oves, Mohammad and Ismail, Iqbal M. I. and Qari, Huda A. and Umar, Khalid and Mohamad Ibrahim, Mohamad Nasir},
	month = may,
	year = {2020},
	pmid = {32509720},
	pmcid = {PMC7248377},
	pages = {341},
}

@article{vijayaram_applications_2024,
	title = {Applications of {Green} {Synthesized} {Metal} {Nanoparticles} — a {Review}},
	volume = {202},
	issn = {1559-0720},
	url = {https://doi.org/10.1007/s12011-023-03645-9},
	doi = {10.1007/s12011-023-03645-9},
	language = {en},
	number = {1},
	urldate = {2025-01-02},
	journal = {Biol Trace Elem Res},
	author = {Vijayaram, Seerengaraj and Razafindralambo, Hary and Sun, Yun-Zhang and Vasantharaj, Seerangaraj and Ghafarifarsani, Hamed and Hoseinifar, Seyed Hossein and Raeeszadeh, Mahdieh},
	month = jan,
	year = {2024},
	pages = {360--386},
}

@article{shahalaei_review_2024,
	title = {A review of metallic nanoparticles: present issues and prospects focused on the preparation methods, characterization techniques, and their theranostic applications},
	volume = {12},
	issn = {2296-2646},
	shorttitle = {A review of metallic nanoparticles},
	url = {https://www.frontiersin.org/journals/chemistry/articles/10.3389/fchem.2024.1398979/full},
	doi = {10.3389/fchem.2024.1398979},
	language = {English},
	urldate = {2025-01-02},
	journal = {Front. Chem.},
	author = {Shahalaei, Mona and Azad, Abul Kalam and Sulaiman, Wan Mohd Azizi Wan and Derakhshani, Atefeh and Mofakham, Elmira Banaee and Mallandrich, Mireia and Kumarasamy, Vinoth and Subramaniyan, Vetriselvan},
	month = aug,
	year = {2024},
	note = {Publisher: Frontiers},
}

@article{altammar_review_2023,
	title = {A review on nanoparticles: characteristics, synthesis, applications, and challenges},
	volume = {14},
	issn = {1664-302X},
	shorttitle = {A review on nanoparticles},
	url = {https://www.ncbi.nlm.nih.gov/pmc/articles/PMC10168541/},
	doi = {10.3389/fmicb.2023.1155622},
	urldate = {2025-01-02},
	journal = {Front Microbiol},
	author = {Altammar, Khadijah A.},
	month = apr,
	year = {2023},
	pmid = {37180257},
	pmcid = {PMC10168541},
	pages = {1155622},
}

@article{li_continuous_2020,
	title = {Continuous scanning for {Bragg} coherent {X}-ray imaging},
	volume = {10},
	doi = {10.1038/s41598-020-69678-5},
	number = {1},
	journal = {Scientific Reports},
	author = {Li, Ni and Dupraz, Maxime and Wu, Longfei and Leake, Steven J. and Resta, Andrea and Carnis, Jérôme and Labat, Stéphane and Almog, Ehud and Rabkin, Eugen and Favre-Nicolin, Vincent and Picca, Frédéric-Emmanuel and Berenguer, Felisa and Poll, Rim van de and Hofmann, Jan P. and Vlad, Alina and Thomas, Olivier and Garreau, Yves and Coati, Alessandro and Richard, Marie-Ingrid},
	month = jul,
	year = {2020},
	note = {Publisher: Springer Science and Business Media LLC},
}

@misc{johansson_micron-scale_2022,
	title = {Micron-scale heterogeneous catalysis with {Bayesian} force fields from first principles and active learning},
	url = {http://arxiv.org/abs/2204.12573},
	doi = {10.48550/arXiv.2204.12573},
	urldate = {2023-09-18},
	publisher = {arXiv},
	author = {Johansson, Anders and Xie, Yu and Owen, Cameron J. and Lim, Jin Soo and Sun, Lixin and Vandermause, Jonathan and Kozinsky, Boris},
	month = apr,
	year = {2022},
	note = {arXiv:2204.12573 [physics]},
}

@article{vandermause_active_2022,
	title = {Active learning of reactive {Bayesian} force fields: {Application} to heterogeneous hydrogen-platinum catalysis dynamics},
	volume = {13},
	issn = {2041-1723},
	shorttitle = {Active learning of reactive {Bayesian} force fields},
	url = {http://arxiv.org/abs/2106.01949},
	doi = {10.1038/s41467-022-32294-0},
	number = {1},
	urldate = {2023-10-17},
	journal = {Nat Commun},
	author = {Vandermause, Jonathan and Xie, Yu and Lim, Jin Soo and Owen, Cameron J. and Kozinsky, Boris},
	month = sep,
	year = {2022},
	note = {arXiv:2106.01949 [cond-mat, physics:physics]},
	pages = {5183},
}

@article{senftlereaxff2016,
	title = {The {ReaxFF} reactive force-field: development, applications and future directions},
	volume = {2},
	issn = {2057-3960},
	shorttitle = {The {ReaxFF} reactive force-field},
	url = {https://www.nature.com/articles/npjcompumats201511},
	doi = {10.1038/npjcompumats.2015.11},
	language = {en},
	number = {1},
	urldate = {2024-07-16},
	journal = {npj Comput Mater},
	author = {Senftle, Thomas P. and Hong, Sungwook and Islam, Md Mahbubul and Kylasa, Sudhir B. and Zheng, Yuanxia and Shin, Yun Kyung and Junkermeier, Chad and Engel-Herbert, Roman and Janik, Michael J. and Aktulga, Hasan Metin and Verstraelen, Toon and Grama, Ananth and van Duin, Adri C. T.},
	month = mar,
	year = {2016},
	note = {Publisher: Nature Publishing Group},
	pages = {1--14},
}

@article{Atlan2023,
author={Atlan, Cl{\'e}ment
and Chatelier, Corentin
and Martens, Isaac
and Dupraz, Maxime
and Viola, Arnaud
and Li, Ni
and Gao, Lu
and Leake, Steven J.
and Sch{\"u}lli, Tobias U.
and Eymery, Jo{\"e}l
and Maillard, Fr{\'e}d{\'e}ric
and Richard, Marie-Ingrid},
title={Imaging the strain evolution of a platinum nanoparticle under electrochemical control},
journal={Nature Materials},
year={2023},
month={Jun},
day={01},
volume={22},
number={6},
pages={754-761},
issn={1476-4660},
doi={10.1038/s41563-023-01528-x},
url={https://doi.org/10.1038/s41563-023-01528-x}
}

@misc{bcdi_2019,
    title = {BCDI Python package, https://github.com/carnisj/bcdi, doi: 10.5281/zenodo.3257616},
    author = {Carnis,~J.},
    year = {2021}
}

@article{carnis_facet-dependent_2021,
	title = {Facet-{Dependent} {Strain} {Determination} in {Electrochemically} {Synthetized} {Platinum} {Model} {Catalytic} {Nanoparticles}},
	issn = {1613-6829},
	doi = {10.1002/smll.202007702},
	language = {eng},
	journal = {Small (Weinheim an Der Bergstrasse, Germany)},
	author = {Carnis, Jérôme and Gao, Lu and Fernández, Sara and Chahine, Gilbert and Schülli, Tobias U. and Labat, Stéphane and Hensen, Emiel J. M. and Thomas, Olivier and Hofmann, Jan P. and Richard, Marie-Ingrid},
	month = mar,
	year = {2021},
	pmid = {33738928},
	pages = {e2007702},
}

@article{clark_high-resolution_2012,
	title = {High-resolution three-dimensional partially coherent diffraction imaging},
	volume = {3},
	copyright = {2012 Nature Publishing Group},
	issn = {2041-1723},
	doi = {10.1038/ncomms1994},
	language = {en},
	urldate = {2019-02-03},
	journal = {Nature Communications},
	author = {Clark, J. N. and Huang, X. and Harder, R. and Robinson, I. K.},
	month = aug,
	year = {2012},
	pages = {993}
}

@article{Dupraz2017,
  year = {2017},
  month = oct,
  publisher = {American Chemical Society ({ACS})},
  volume = {17},
  number = {11},
  pages = {6696--6701},
  author = {M. Dupraz and G. Beutier and T. W. Cornelius and G. Parry and Z. Ren and S. Labat and M.-I. Richard and G. A. Chahine and O. Kovalenko and M. De Boissieu and E. Rabkin and M. Verdier and O. Thomas},
  title = {{3D} Imaging of a Dislocation Loop at the Onset of Plasticity in an Indented Nanocrystal},
  journal = {Nano Letters}
}

@article{Dupraz2020,
author = "Dupraz, Maxime and Leake, Steven J. and Richard, Marie-Ingrid",
title = "{Bragg coherent imaging of nanoprecipitates: role of superstructure reflections}",
journal = "Journal of Applied Crystallography",
year = "2020",
volume = "53",
number = "5",
pages = "1353--1369",
month = "Oct",
}

@article{Favre-Nicolin2011pynx,
author = "Favre-Nicolin, Vincent and Coraux, Johann and Richard, Marie-Ingrid and Renevier, Hubert",
title = "{Fast computation of scattering maps of nanostructures using graphical processing units}",
journal = "Journal of Applied Crystallography",
year = "2011",
volume = "44",
number = "3",
pages = "635--640",
month = "Jun",
}

@article{favre-nicolin_free_2019,
	title = {Free Log-Likelihood as an Unbiased Metric for Coherent Diffraction Imaging},
	language = {en},
	urldate = {2019-08-21},
	journal = {Sci. Rep.},
	author = {Favre-Nicolin, Vincent and Leake, Steven and Chushkin, Yuriy},
	month = apr,
    volume={10},
    pages={2664},
    year={2020}
}

@article{favre-nicolin_pynx_2020,
	title = {{PyNX}: high-performance computing toolkit for coherent {X}-ray imaging based on operators},
	volume = {53},
	copyright = {Copyright (c) 2020 International Union of Crystallography},
	issn = {1600-5767},
	shorttitle = {{PyNX}},
	url = {https://journals.iucr.org/j/issues/2020/05/00/zy5006/},
	doi = {10.1107/S1600576720010985},
	language = {en},
	number = {5},
	urldate = {2021-01-27},
	journal = {Journal of Applied Crystallography},
	author = {Favre-Nicolin, V. and Girard, G. and Leake, S. and Carnis, J. and Chushkin, Y. and Kieffer, J. and Paleo, P. and Richard, M.-I.},
	month = oct,
	year = {2020},
	pages = {1404--1413}
}

@article{fienup_reconstruction_1978,
	title = {Reconstruction of an object from the modulus of its {Fourier} transform},
	volume = {3},
	copyright = {\&\#169; 1978 Optical Society of America},
	issn = {1539-4794},
	doi = {10.1364/OL.3.000027},
	language = {EN},
	number = {1},
	urldate = {2019-02-08},
	journal = {Optics Letters},
	author = {Fienup, J. R.},
	month = jul,
	year = {1978},
	pages = {27--29}
}

@article{Fienup:82,
author = {J. R. Fienup},
journal = {Appl. Opt.},
number = {15},
pages = {2758--2769},
publisher = {OSA},
title = {Phase retrieval algorithms: a comparison},
volume = {21},
month = {Aug},
year = {1982},
}

@article{carnis_twin_2021,
	title = {Twin boundary migration in an individual platinum nanocrystal during catalytic {CO} oxidation},
	volume = {12},
	copyright = {2021 The Author(s)},
	issn = {2041-1723},
	url = {https://www.nature.com/articles/s41467-021-25625-0},
	doi = {10.1038/s41467-021-25625-0},
	language = {en},
	number = {1},
	urldate = {2021-09-23},
	journal = {Nat Commun},
	author = {Carnis, Jérôme and Kshirsagar, Aseem Rajan and Wu, Longfei and Dupraz, Maxime and Labat, Stéphane and Texier, Michaël and Favre, Luc and Gao, Lu and Oropeza, Freddy E. and Gazit, Nimrod and Almog, Ehud and Campos, Andrea and Micha, Jean-Sébastien and Hensen, Emiel J. M. and Leake, Steven J. and Schülli, Tobias U. and Rabkin, Eugen and Thomas, Olivier and Poloni, Roberta and Hofmann, Jan P. and Richard, Marie-Ingrid},
	month = sep,
	year = {2021},
	note = {Bandiera\_abtest: a
Cc\_license\_type: cc\_by
Cg\_type: Nature Research Journals
Number: 1
Primary\_atype: Research
Publisher: Nature Publishing Group
Subject\_term: Heterogeneous catalysis;Materials for energy and catalysis
Subject\_term\_id: heterogeneous-catalysis;materials-for-energy-and-catalysis},
	pages = {5385},
}

@article{larsen_atomic_2017,
	title = {The atomic simulation environment—a {Python} library for working with atoms},
	volume = {29},
	issn = {0953-8984},
	url = {https://dx.doi.org/10.1088/1361-648X/aa680e},
	doi = {10.1088/1361-648X/aa680e},
	language = {en},
	number = {27},
	urldate = {2025-01-03},
	journal = {J. Phys.: Condens. Matter},
	author = {Larsen, Ask Hjorth and Mortensen, Jens Jørgen and Blomqvist, Jakob and Castelli, Ivano E. and Christensen, Rune and Dułak, Marcin and Friis, Jesper and Groves, Michael N. and Hammer, Bjørk and Hargus, Cory and Hermes, Eric D. and Jennings, Paul C. and Jensen, Peter Bjerre and Kermode, James and Kitchin, John R. and Kolsbjerg, Esben Leonhard and Kubal, Joseph and Kaasbjerg, Kristen and Lysgaard, Steen and Maronsson, Jón Bergmann and Maxson, Tristan and Olsen, Thomas and Pastewka, Lars and Peterson, Andrew and Rostgaard, Carsten and Schiøtz, Jakob and Schütt, Ole and Strange, Mikkel and Thygesen, Kristian S. and Vegge, Tejs and Vilhelmsen, Lasse and Walter, Michael and Zeng, Zhenhua and Jacobsen, Karsten W.},
	month = jun,
	year = {2017},
	note = {Publisher: IOP Publishing},
	pages = {273002},
}

@article{Foiles1986,
  title = {Embedded-atom-method functions for the fcc metals Cu, Ag, Au, Ni, Pd, Pt, and their alloys},
  author = {Foiles, S. M. and Baskes, M. I. and Daw, M. S.},
  journal = {Phys. Rev. B},
  volume = {33},
  issue = {12},
  pages = {7983--7991},
  numpages = {0},
  year = {1986},
  month = {Jun},
  publisher = {American Physical Society},
  doi = {10.1103/PhysRevB.33.7983},
  url = {https://link.aps.org/doi/10.1103/PhysRevB.33.7983}
}

@article{gerchberg_practical_1972,
	title = {A Practical Algorithm for the Determination of the Phase from Image and Diffraction Plane Pictures},
	volume = {35},
	journal = {Optik},
	author = {Gerchberg, RW and Saxton, Owen},
	year = {1972},
	pages = {237--246}
}

@article{Grochola2005,
  year = {2005},
  month = nov,
  publisher = {{AIP} Publishing},
  volume = {123},
  number = {20},
  pages = {204719},
  author = {Gregory Grochola and Salvy P. Russo and Ian K. Snook},
  title = {On fitting a gold embedded atom method potential using the force matching method},
  journal = {The Journal of Chemical Physics}
}

@misc{grothausmann_facet_nodate,
	title = {Facet {Analyser}: {ParaView} plugin for automated facet detection and measurement of interplanar angles of tomographic objects},
	language = {en},
	author = {Grothausmann, Roman and Beare, Richard},
	pages = {9}
}

@article{grothausmann_automated_2012,
	title = {Automated quantitative 3D analysis of faceting of particles in tomographic datasets},
	volume = {122},
	issn = {1879-2723},
	doi = {10.1016/j.ultramic.2012.07.024},
	language = {eng},
	journal = {Ultramicroscopy},
	author = {Grothausmann, Roman and Fiechter, Sebastian and Beare, Richard and Lehmann, Gaëtan and Kropf, Holger and Vinod Kumar, Goarke Sanjeeviah and Manke, Ingo and Banhart, John},
	month = nov,
	year = {2012},
	pages = {65--75}
}

@article{Huang2008,
author={Huang, W. J.
and Sun, R.
and Tao, J.
and Menard, L. D.
and Nuzzo, R. G.
and Zuo, J. M.},
title={Coordination-dependent surface atomic contraction in nanocrystals revealed by coherent diffraction},
journal={Nature Materials},
year={2008},
month={Apr},
day={01},
volume={7},
number={4},
pages={308-313},
issn={1476-4660},
}

@article{Ibach1997,
title = {The role of surface stress in reconstruction, epitaxial growth and stabilization of mesoscopic structures},
journal = {Surface Science Reports},
volume = {29},
number = {5},
pages = {195-263},
year = {1997},
issn = {0167-5729},
author = {Harald Ibach}
}

@article{kim_active_2018,
	title = {Active site localization of methane oxidation on {Pt} nanocrystals},
	volume = {9},
	copyright = {2018 The Author(s)},
	issn = {2041-1723},
	url = {https://www.nature.com/articles/s41467-018-05464-2},
	doi = {10.1038/s41467-018-05464-2},
	language = {en},
	number = {1},
	urldate = {2018-10-12},
	journal = {Nature Communications},
	author = {Kim, Dongjin and Chung, Myungwoo and Carnis, Jerome and Kim, Sungwon and Yun, Kyuseok and Kang, Jinback and Cha, Wonsuk and Cherukara, Mathew J. and Maxey, Evan and Harder, Ross and Sasikumar, Kiran and Sankaranarayanan, Subramanian K. R. S. and Zozulya, Alexey and Sprung, Michael and Riu, Dohhyung and Kim, Hyunjung},
	month = aug,
	year = {2018},
	pages = {3422}
}

@article{kim_single_nodate,
	title = {Single alloy nanoparticle x-ray imaging during a catalytic reaction},
	volume = {7},
	url = {https://www.science.org/doi/10.1126/sciadv.abh0757},
	doi = {10.1126/sciadv.abh0757},
	number = {40},
	urldate = {2021-10-08},
	journal = {Science Advances},
	author = {Kim, Young Yong and Keller, Thomas F. and Goncalves, Tiago J. and Abuin, Manuel and Runge, Henning and Gelisio, Luca and Carnis, Jerome and Vonk, Vedran and Plessow, Philipp N. and Vartaniants, Ivan A. and Stierle, Andreas},
	note = {Publisher: American Association for the Advancement of Science},
	pages = {eabh0757},
    year = {2021},
}

@article{Lammps1995,
    title = {Fast Parallel Algorithms for Short-Range Molecular Dynamics},
    author = {S. Plimpton}, 
    journal = {J Comp Phys},
    volume = {117},
    pages = {1-19},
    year = {1995}
}

@article{Leake2019,
author = "Leake, Steven J. and Chahine, Gilbert A. and Djazouli, Hamid and Zhou, Tao and Richter, Carsten and Hilhorst, Jan and Petit, Lucien and Richard, Marie-Ingrid and Morawe, Christian and Barrett, Raymond and Zhang, Lin and Homs-Regojo, Roberto A. and Favre-Nicolin, Vincent and Boesecke, Peter and Sch{\"{u}}lli, Tobias U.",
title = "{The Nanodiffraction beamline ID01/ESRF: a microscope for imaging strain and structure}",
journal = "Journal of Synchrotron Radiation",
year = "2019",
volume = "26",
number = "2",
pages = "571--584",
month = "Mar",
doi = {10.1107/S160057751900078X},
url = {https://doi.org/10.1107/S160057751900078X},
}

@article{luke_relaxed_2004,
	title = {Relaxed Averaged Alternating Reflections for Diffraction Imaging},
	volume = {21},
	issn = {0266-5611},
	doi = {10.1088/0266-5611/21/1/004},
	language = {en},
	number = {1},
	urldate = {2019-02-08},
	journal = {Inverse Probl.},
	author = {Luke, D. Russell},
	month = nov,
	year = {2004},
	pages = {37--50}
}

@article{marchesini_x-ray_2003,
	title = {X-Ray Image Reconstruction from a Diffraction Pattern Alone},
	volume = {68},
	url = {https://link.aps.org/doi/10.1103/PhysRevB.68.140101},
	doi = {10.1103/PhysRevB.68.140101},
	number = {14},
	urldate = {2019-02-08},
	journal = {Phys. Rev. B},
	author = {Marchesini, S. and He, H. and Chapman, H. N. and Hau-Riege, S. P. and Noy, A. and Howells, M. R. and Weierstall, U. and Spence, J. C. H.},
	month = oct,
	year = {2003},
	pages = {140101}
}

@article{mavrikakis_1998,
  title = {Effect of Strain on the Reactivity of Metal Surfaces},
  author = {Mavrikakis, M. and Hammer, B. and N\o{}rskov, J. K.},
  journal = {Phys. Rev. Lett.},
  volume = {81},
  issue = {13},
  pages = {2819--2822},
  numpages = {0},
  year = {1998},
  month = {Sep},
  publisher = {American Physical Society},
}

@article{Mishin1999,
  year = {1999},
  month = feb,
  publisher = {American Physical Society ({APS})},
  volume = {59},
  number = {5},
  pages = {3393--3407},
  author = {Y. Mishin and D. Farkas and M. J. Mehl and D. A. Papaconstantopoulos},
  title = {Interatomic potentials for monoatomic metals from experimental data andab initiocalculations},
  journal = {Physical Review B}
}

@article{newton_three-dimensional_2010,
	title = {Three-dimensional imaging of strain in a single {ZnO} nanorod},
	volume = {9},
	copyright = {© 2010 Nature Publishing Group},
	issn = {1476-1122},
	url = {http://www.nature.com/nmat/journal/v9/n2/full/nmat2607.html},
	doi = {10.1038/nmat2607},
	language = {en},
	number = {2},
	urldate = {2013-10-15},
	journal = {Nature Materials},
	author = {Newton, Marcus C. and Leake, Steven J. and Harder, Ross and Robinson, Ian K.},
	month = feb,
	year = {2010},
	pages = {120--124},
}

@article{passos_three-dimensional_2020,
	title = {Three-dimensional strain dynamics govern the hysteresis in heterogeneous catalysis},
	volume = {11},
	copyright = {2020 The Author(s)},
	issn = {2041-1723},
	url = {https://www.nature.com/articles/s41467-020-18622-2},
	doi = {10.1038/s41467-020-18622-2},
	language = {en},
	number = {1},
	urldate = {2020-12-26},
	journal = {Nature Communications},
	author = {Passos, Aline R. and Rochet, Amélie and Manente, Luiza M. and Suzana, Ana F. and Harder, Ross and Cha, Wonsuk and Meneau, Florian},
	month = sep,
	year = {2020},
	pages = {4733}
}

@article{Ponchut_2011,
	doi = {10.1088/1748-0221/6/01/c01069},
	url = {https://doi.org/10.1088/1748-0221/6/01/c01069},
	year = 2011,
	month = {jan},
	publisher = {{IOP} Publishing},
	volume = {6},
	number = {01},
	pages = {C01069--C01069},
	author = {C Ponchut and J M Rigal and J Cl{\'{e}}ment and E Papillon and A Homs and S Petitdemange},
	title = {{MAXIPIX}, a fast readout photon-counting X-ray area detector for synchrotron applications},
	journal = {Journal of Instrumentation}
}

@article{Prakash2016,
title = {Nanosculpt: A methodology for generating complex realistic configurations for atomistic simulations},
journal = {MethodsX},
volume = {3},
pages = {219-230},
year = {2016},
issn = {2215-0161},
author = {A. Prakash and M. Hummel and S. Schmauder and E. Bitzek}
}

@article{robinson_coherent_2009,
	title = {Coherent {X}-Ray Diffraction Imaging of Strain at The Nanoscale},
	volume = {8},
	copyright = {© 2009 Nature Publishing Group},
	issn = {1476-1122},
	url = {http://www.nature.com/nmat/journal/v8/n4/abs/nmat2400.html},
	doi = {10.1038/nmat2400},
	language = {en},
	number = {4},
	urldate = {2013-10-06},
	journal = {Nat. Mater.},
	author = {Robinson, Ian and Harder, Ross},
	month = apr,
	year = {2009},
	pages = {291--298}
}

@misc{Rodney2010,
  title={Merlin in a nutshell},
  author={David Rodney},
  howpublished={Unpublished},
  volume={},
  number={},
  pages={},
  year={2010},
  publisher={}
}

@article{dupraz_imaging_2022,
	title = {Imaging the facet surface strain state of supported multi-faceted {Pt} nanoparticles during reaction},
	volume = {13},
	issn = {2041-1723},
	url = {http://dx.doi.org/10.1038/s41467-022-30592-1},
	doi = {10.1038/s41467-022-30592-1},
	number = {1},
	journal = {Nature Communications},
	author = {Dupraz, Maxime and Li, Ni and Carnis, Jérôme and Wu, Longfei and Labat, Stéphane and Chatelier, Corentin and van de Poll, Rim and Hofmann, Jan P. and Almog, Ehud and Leake, Steven J. and Watier, Yves and Lazarev, Sergey and Westermeier, Fabian and Sprung, Michael and Hensen, Emiel J. M. and Thomas, Olivier and Rabkin, Eugen and Richard, Marie-Ingrid},
	month = may,
	year = {2022},
	note = {Publisher: Springer Science and Business Media LLC},
}

@article{gibbs_method_1873,
	title = {A method of geometrical representation of the thermodynamic properties of substances by means of surfaces},
	volume = {2},
	journal = {Transactions of the Connecticut Academy of Arts and Sciences},
	author = {Gibbs, J.W.},
	year = {1873},
	pages = {382-- 404},
}

@article{wulffzur1901,
	title = {Zur {Frage} der {Geschwindigkeit} des {Wachsthums} und der {Aufl\"{o}sung} der {Krystallfl\"{a}chen}},
	volume = {34},
	journal = {Zeitschrift f\"{u}r Kristallographie},
	author = {Wulff, G.},
	year = {1901},
	pages = {449},
}

@article{Sheng2011,
  title = {Highly optimized embedded-atom-method potentials for fourteen fcc metals},
  author = {Sheng, H. W. and Kramer, M. J. and Cadien, A. and Fujita, T. and Chen, M. W.},
  journal = {Phys. Rev. B},
  volume = {83},
  issue = {13},
  pages = {134118},
  numpages = {20},
  year = {2011},
  month = {Apr},
  publisher = {American Physical Society},
  doi = {10.1103/PhysRevB.83.134118},
  url = {https://link.aps.org/doi/10.1103/PhysRevB.83.134118}
}

@article{Stukowski2009,
	title = {Visualization and analysis of atomistic simulation data with {OVITO}–the {Open} {Visualization} {Tool}},
	volume = {18},
	issn = {0965-0393},
	url = {https://doi.org/10.1088/0965-0393/18/1/015012},
	doi = {10.1088/0965-0393/18/1/015012},
	language = {en},
	number = {1},
	urldate = {2021-05-24},
	journal = {Modelling and Simulation in Materials Science and Engineering},
	author = {Stukowski, Alexander},
	month = dec,
	year = {2009},
	pages = {015012}
}

@article{Sun2015,
author={Sun, Xiuhui
and Jiang, Kezhu
and Zhang, Nan
and Guo, Shaojun
and Huang, Xiaoqing},
title={Crystalline Control of {\{}111{\}} Bounded Pt3Cu Nanocrystals: Multiply-Twinned {Pt}{$_3$}{Cu} Icosahedra with Enhanced Electrocatalytic Properties},
journal={ACS Nano},
year={2015},
month={Jul},
day={28},
publisher={American Chemical Society},
volume={9},
number={7},
pages={7634-7640},
issn={1936-0851},
}

@article{tian_synthesis_2007,
	title = {Synthesis of {Tetrahexahedral} {Platinum} {Nanocrystals} with {High}-{Index} {Facets} and {High} {Electro}-{Oxidation} {Activity}},
	volume = {316},
	issn = {0036-8075, 1095-9203},
	url = {http://www.sciencemag.org/cgi/doi/10.1126/science.1140484},
	doi = {10.1126/science.1140484},
	language = {en},
	number = {5825},
	urldate = {2018-08-09},
	journal = {Science},
	author = {Tian, N. and Zhou, Z.-Y. and Sun, S.-G. and Ding, Y. and Wang, Z. L.},
	month = may,
	year = {2007},
	pages = {732--735}
}

@article{Tran2016,
author={Tran, Richard
and Xu, Zihan
and Radhakrishnan, Balachandran
and Winston, Donald
and Sun, Wenhao
and Persson, Kristin A.
and Ong, Shyue Ping},
title={Surface energies of elemental crystals},
journal={Scientific Data},
year={2016},
month={Sep},
day={13},
volume={3},
number={1},
pages={160080},
issn={2052-4463},
doi={10.1038/sdata.2016.80},
url={https://doi.org/10.1038/sdata.2016.80}
}

@article{Tran2019,
title = {Anisotropic work function of elemental crystals},
journal = {Surface Science},
volume = {687},
pages = {48-55},
year = {2019},
issn = {0039-6028},
doi = {https://doi.org/10.1016/j.susc.2019.05.002},
url = {https://www.sciencedirect.com/science/article/pii/S003960281930127X},
author = {Richard Tran and Xiang-Guo Li and Joseph H. Montoya and Donald Winston and Kristin Aslaug Persson and Shyue Ping Ong}
}

@article{ulvestad_situ_2016,
	title = {In {Situ} 3D {Imaging} of {Catalysis} {Induced} {Strain} in {Gold} {Nanoparticles}},
	volume = {7},
	issn = {1948-7185},
	language = {en},
	number = {15},
	urldate = {2018-08-22},
	journal = {The Journal of Physical Chemistry Letters},
	author = {Ulvestad, Andrew and Sasikumar, Kiran and Kim, Jong Woo and Harder, Ross and Maxey, Evan and Clark, Jesse N. and Narayanan, Badri and Deshmukh, Sanket A. and Ferrier, Nicola and Mulvaney, Paul and Sankaranarayanan, Subramanian K. R. S. and Shpyrko, Oleg G.},
	month = aug,
	year = {2016},
	pages = {3008--3013}
}

@article{Wang2013,
author={Wang, Deli
and Xin, Huolin L.
and Hovden, Robert
and Wang, Hongsen
and Yu, Yingchao
and Muller, David A.
and DiSalvo, Francis J.
and Abru{\~{n}}a, H{\'e}ctor D.},
title={Structurally ordered intermetallic platinum--cobalt core--shell nanoparticles with enhanced activity and stability as oxygen reduction electrocatalysts},
journal={Nature Materials},
year={2013},
month={Jan},
day={01},
volume={12},
number={1},
pages={81-87},
issn={1476-4660},
}

@article{watari_differential_2011,
	title = {Differential stress induced by thiol adsorption on facetted nanocrystals},
	volume = {10},
	issn = {1476-1122, 1476-4660},
	url = {http://www.nature.com/articles/nmat3124},
	doi = {10.1038/nmat3124},
	language = {en},
	number = {11},
	urldate = {2019-03-05},
	journal = {Nat. Mater.},
	author = {Watari, Moyu and McKendry, Rachel A. and Vögtli, Manuel and Aeppli, Gabriel and Soh, Yeong-Ah and Shi, Xiaowen and Xiong, Gang and Huang, Xiaojing and Harder, Ross and Robinson, Ian K.},
	month = nov,
	year = {2011},
	pages = {862--866}
}

@article{Williams2006,
  year = {2006},
  month = may,
  publisher = {{IOP} Publishing},
  volume = {14},
  number = {5},
  pages = {817--833},
  author = {P L Williams and Y Mishin and J C Hamilton},
  title = {An embedded-atom potential for the {Cu}{\textendash}{Ag} system},
  journal = {Modelling and Simulation in Materials Science and Engineering}
}

@article{Winterbottom1967,
  year = {1967},
  month = feb,
  publisher = {Elsevier {BV}},
  volume = {15},
  number = {2},
  pages = {303--310},
  author = {W.L Winterbottom},
  title = {Equilibrium shape of a small particle in contact with a foreign substrate},
  journal = {Acta Metallurgica}
}

@misc{Zheng2019,
      title={Grain Boundary Properties of Elemental Metals}, 
      author={Hui Zheng and Xiang-Guo Li and Richard Tran and Chi Chen and Matthew Horton and Donny Winston and Kristin Aslaug Persson and Shyue Ping Ong},
      year={2019},
      eprint={1907.08905},
      archivePrefix={arXiv},
      primaryClass={cond-mat.mtrl-sci}
}

@article{Zhou2004,
  doi = {10.1103/physrevb.69.144113},
  url = {https://doi.org/10.1103/physrevb.69.144113},
  year = {2004},
  month = apr,
  publisher = {American Physical Society ({APS})},
  volume = {69},
  number = {14},
  pages = {144113},  
  author = {X. W. Zhou and R. A. Johnson and H. N. G. Wadley},
  title = {Misfit-energy-increasing dislocations in vapor-deposited {CoFe}/{NiFe} multilayers},
  journal = {Physical Review B}
}

@article{atlan_probing_2025,
	title = {Probing {Strain} in {Individual} {Palladium} {Nanocrystals} during {Electrochemically} {Induced} {Phase} {Transitions}},
	volume = {147},
	issn = {0002-7863},
	url = {https://doi.org/10.1021/jacs.5c05102},
	doi = {10.1021/jacs.5c05102},
	number = {29},
	urldate = {2025-07-28},
	journal = {J. Am. Chem. Soc.},
	publisher = {American Chemical Society},
	author = {Atlan, Clément and Chatelier, Corentin and Ngoipala, Apinya and Olson, Kyle and Viola, Arnaud and Bellec, Ewen and Grimes, Michael and Gilles, Bruno and Qamar, Minaam and Mrovec, Matous and Leake, Steven J. and Eymery, Joël and Schülli, Tobias U. and Vandichel, Matthias and Richard, Marie-Ingrid and Maillard, Frédéric},
	month = jul,
	year = {2025},
	pages = {25417--25428},
}

@article{chatelier_unveiling_2024,
	title = {Unveiling {Core}–{Shell} {Structure} {Formation} in a {Ni3Fe} {Nanoparticle} with {In} {Situ} {Multi}-{Bragg} {Coherent} {Diffraction} {Imaging}},
	volume = {18},
	issn = {1936-0851},
	url = {https://doi.org/10.1021/acsnano.3c11534},
	doi = {10.1021/acsnano.3c11534},
	number = {21},
	urldate = {2024-06-10},
	journal = {ACS Nano},
	author = {Chatelier, Corentin and Atlan, Clément and Dupraz, Maxime and Leake, Steven and Li, Ni and Schülli, Tobias U. and Levi, Mor and Rabkin, Eugen and Favre, Luc and Labat, Stéphane and Eymery, Joël and Richard, Marie-Ingrid},
	month = may,
	year = {2024},
	pages = {13517--13527},
}

@misc{qamar_hydride_2026,
	title = {Hydride formation and phase separation in palladium nanoparticles from a transferable atomic cluster expansion potential},
	url = {http://arxiv.org/abs/2606.09341},
	doi = {10.48550/arXiv.2606.09341},
	urldate = {2026-09-24},
	publisher = {arXiv},
	author = {Qamar, Minaam and Ngoipala, Apinya and Mrovec, Matous and Vandichel, Matthias and Drautz, Ralf},
	month = jun,
	year = {2026},
	note = {arXiv:2606.09341 [cond-mat.mtrl-sci]},
}

\section*{Acknowledgements}

We acknowledge funding from ERC under the European Union’s Horizon 2020 research and innovation programme (grant agreement no. 818823) and under the European Union's Horizon Europe programme (grant agreement no. 101201163). We also thank the support by a grant from the Ministry of Science \& Technology, Israel and CNRS, France.

\section*{Competing interest}

The authors declare no competing interests.

\section*{Additional information}

Supplementary information is available for this paper.

\end{document}